\documentclass[conference,compsoc]{IEEEtran}

\ifCLASSOPTIONcompsoc
  \usepackage[nocompress]{cite}
\else
  \usepackage{cite}
\fi

\ifCLASSINFOpdf
\else
\fi

\newcommand{\wg}{\mbox{WorldGuard}\xspace}
\newcommand{\sys}{\mbox{\textsc{WorldClave}}\xspace}
\newcommand{\wgM}{\mbox{\textsc{wgMarker}}\xspace}
\newcommand{\wgC}{\mbox{\textsc{wgChecker}}\xspace}

\newcommand{\ros}{\mbox{ROS~2}\xspace}
\usepackage{xspace}
\usepackage[nointegrals]{wasysym}
\usepackage{pifont}
\usepackage{mdframed}
\usepackage[T1]{fontenc}
\usepackage[scaled=0.8]{beramono}

\usepackage{pgfplots}
\pgfplotsset{compat=1.18}

\usepackage{subcaption}
\usetikzlibrary{patterns}

\usepackage{cite}
\PassOptionsToPackage{hyphens}{url}
\usepackage[hyphens]{url}
\PassOptionsToPackage{breaklinks,colorlinks}{hyperref}
\usepackage[breaklinks,colorlinks]{hyperref}

\usepackage{epigraph}
\hypersetup{
  colorlinks,
  linkcolor={red!50!black},
  citecolor={blue!50!black},
  urlcolor={blue!50!black}
}
\usepackage{colortbl}

\usepackage{amsmath,amsopn,amssymb,amsthm}
\usepackage{endnotes,microtype,xspace,graphicx,fancyvrb,multirow}
\usepackage{booktabs}
\usepackage{array,underscore,relsize}
\usepackage{fancyhdr}
\usepackage{enumitem}
\usepackage{csquotes}
\usepackage[]{subcaption}
\usepackage[normalem]{ulem}

\usepackage{tikz}
\usepackage{mathdots}
\usepackage{cancel}
\usepackage{color}
\usepackage{gensymb}
\usepackage{tabularx}
\usetikzlibrary{fadings}
\usepackage{calligra}

\usepackage{fp}
\usepackage{siunitx}

\usepackage[normalem]{ulem}
\usepackage{tcolorbox}

\usepackage{balance}
\usepackage{multicol}
\usepackage{makecell}

\usepackage{arydshln} %

\usepackage{stfloats}

\usepackage{xstring}
\newcommand{\PP}[1]{
\vspace{2px}
\noindent{\bf \IfEndWith{#1}{.}{#1}{#1.}}
}

\newcommand{\boxbeg}{
\vspace{2px}
\noindent\begin{tabular}{|l|}\hline
\begin{minipage}{3.2in}
\vspace{2px}
\noindent
}

\newcommand{\boxend}{
\vspace{2px}
\end{minipage}\\ \hline
\end{tabular}
\vspace{-10pt}
}

\definecolor{darkolivegreen}{rgb}{0.33, 0.42, 0.18}

\usepackage{tikz}

\usepackage{colortbl}   %
\usepackage{makecell}   %

\usetikzlibrary{calc}
\usepgfplotslibrary{groupplots}

\usetikzlibrary{arrows.meta}

\begin{document}
\title{\sys: Extending Enclave Boundaries to Devices \\ for Trusted Robotic Workloads}

\author{
\IEEEauthorblockN{
Hayoung Kang\textsuperscript{1},
Sujin Park\textsuperscript{2},
Seonghwan Park\textsuperscript{3},
Taesoo Kim\textsuperscript{4,5},
Donghyun Kwon\textsuperscript{3},
Shinyoung Ahn\textsuperscript{1},
Sungin Jung\textsuperscript{1}
}
\IEEEauthorblockA{
\textsuperscript{1}Electronics and Telecommunications Research Institute,
\textsuperscript{2}Google,
\textsuperscript{3}Pusan National University,\\
\textsuperscript{4}Georgia Institute of Technology,
\textsuperscript{5}Microsoft
}
\IEEEauthorblockA{
E-mails: \{kanghy, syahn, sijung\}@etri.re.kr, sujinpk@google.com,
\{starjara, kwondh\}@pusan.ac.kr, taesoo@gatech.edu
}
}

\pagestyle{plain}

\maketitle
\begin{abstract}
A robot's data passes between DMA-capable devices and the software nodes that process it, and sits in DRAM in plaintext throughout, exposed to a compromised kernel or a rogue DMA device. Existing TEEs either shut devices out of protected memory or admit them only into a whole VM or one of two worlds, never into the domain of the individual node that consumes their data. We present \sys, a TEE on RISC-V \wg in which one checker rule admits a node's code and its devices to the node's memory, under World IDs (WIDs) of one namespace. Giving each node a WID requires virtualizing the hardware's 32 WIDs, and we show that reclaiming a bus-level identity is a system-wide revocation: the identity's lines must be removed from every core's caches before its permission is withdrawn, and the permissions of the host and devices sharing a region must be left intact, since they cannot fault to recover them. Tracing these requirements through the hardware, we found three defects in an open WorldGuard implementation whose caches propagated WIDs incorrectly, identified an eviction channel such caches open to the host and to rogue devices and closed it in hardware, and argue that the specification must state the cache behavior a TEE relies on. We validate \sys on an FPGA and QEMU with \ros, supplying DDS inside the enclave and sharing memory among nodes and devices without the host. It blocks a compromised host, unauthorized enclaves, and unregistered devices, and wakes a waiting node $5\times$ faster than Keystone. A SLAM and planning pipeline fed by a DMA device runs with the \ros client stack unchanged, within a single-threaded subset of \ros.
\end{abstract}
\section{Introduction}
\label{s:intro}

Robotic systems are dataflow pipelines. The Robot Operating System~2 (\ros)~\cite{ros2} structures them as nodes---a LiDAR driver, localization, mapping, planning, motor control---that exchange messages through Data Distribution Service (DDS)~\cite{dds} publish-subscribe every control period. A realistic autonomous driving stack comprises dozens of nodes~\cite{autoware}: a few large ones on its paths from sensor to actuator, alongside many small ones, each needing a domain of its own. Both ends of those paths are devices: a sensor's direct memory access (DMA) engine writes its readings into memory, and an actuator controller reads its commands the same way. A reading thus crosses several nodes and device boundaries before it becomes a command, in plaintext in DRAM throughout.

Robots run networked software and carry DMA-capable peripherals. An attacker can gain root through a kernel vulnerability~\cite{cve-2017-15102,cve-2017-7184,cve-2019-19626}; a peripheral off the data path, such as a Wi-Fi chip, can have its firmware compromised over the air~\cite{projectzero-wifi} and turn its DMA against the host~\cite{projectzero-wifi-dma,thunderclap}; and a robot left in the open exposes ports where such a device can be attached~\cite{cve-2019-18579}. Existing \ros defenses, SROS2~\cite{sros2} and namespace or container isolation~\cite{xia2025}, presume a trusted OS~\cite{deng2022} and leave decrypted data in plaintext.

A Trusted Execution Environment (TEE)~\cite{tee} protects data where it sits, but a robot asks something of it that existing TEEs do not provide under one check: a device is not an outsider to shut out but a participant to admit, into the domain of the individual node that consumes its data. Existing designs leave device transactions unchecked~\cite{keystone}, check them but admit no device~\cite{sgx}, admit devices only into a whole VM~\cite{cca,sev-snp,tdx} or one of two worlds~\cite{trustzone}, bind a device to one enclave at a time through bus arbiters of their own~\cite{cure}, or check it under a device-side identifier separate from the boundary drawn around the cores~\cite{siopmp}.

RISC-V WorldGuard~\cite{worldguard} offers a different primitive. It tags every bus transaction with the World ID (WID) of its issuer, core or device, and a checker in front of memory admits the transaction only if that WID is on the region's permission list, held in one of a fixed number of checker slots. This paper presents \sys, a TEE on this primitive in which one checker rule names a node's WID and the WIDs of its devices. Suppose a LiDAR's DMA engine carries WID~30 and the simultaneous localization and mapping (SLAM) node that consumes its scans runs under WID~1: the slot for the scan buffer lists WIDs~30 and~1 and no other, so the engine's writes and the node's reads are admitted by the same rule, while the host, under WID~0, is refused despite its privilege, as is a rogue device under any other WID. The node's map reaches a planner through a second region that lists their two WIDs, and the planner's command reaches the actuator's engine through a third; the host is named on none.

The specification supplies this rule and no more: making it sound for a deployment raises two questions it does not answer. The first is scale. The hardware provides 32 WIDs, shared with the host, the monitor, and every device, so a fixed assignment caps a deployment when it is designed. Lifting the cap means virtualizing WIDs, but a WID is not a tag on translations, like an address-space identifier; it is the access-control identity itself, carried by every bus transaction and cache line. Reclaiming one therefore revokes a permission system-wide: the identity's lines must leave the caches of every core that used it before its permission is withdrawn, or dirty data is lost, and only the departing identity's permission may be withdrawn, since the host and devices cannot fault to recover a lost one. Managed this way, the WID count turns from a hard limit into a cost, near zero while a data path fits the checker's slots.

The second is the caches. The checker sits below them, so a cache hit never reaches it, yet the specification says nothing of how a cache between a marker and a checker carries a WID. We identify three conditions a TEE relies on: a line is hit only under the WID that filled it; one WID's lines can be removed before its permission is withdrawn; and a request the checker would deny evicts nothing. Tracing them through an open WorldGuard implementation~\cite{Vyond}, we found three defects in how its caches propagated WIDs, one of which silently lost data between nodes, and found the third condition unmet: the cache evicted a line before the checker denied the request, so a host recovered 99\% of an enclave's secret by timing its denied requests, and a rogue device evicted every enclave line it requested. We fixed the defects and closed the channel by having the cache consult the checker first, which brings recovery to chance and evictions to none. The conditions reach beyond our design: even where cores are confined by Physical Memory Protection (PMP)~\cite{pmp} and only devices carry WIDs, coherent DMA passes the same caches. We therefore argue that the specification must state them.

The rest of \sys shows that this rule carries a \ros workload with the host off the data path and out of each wake-up. Several WIDs share one region under different permissions, so nodes and devices exchange data without copying it through host memory; the monitor, which owns a waiting enclave's trap vector, resumes a receiver itself; and a participation graph the deployment signs after all images are measured decides who may join a channel. An in-enclave Trusted DDS (TDDS), linked in place of CycloneDDS~\cite{cyclone}, supplies DDS beneath an unmodified client stack.

We implement \sys on a Rocket-based system-on-chip (SoC) on an FPGA~\cite{rocket,Vyond} and on QEMU~\cite{qemu}. The SoC we build on provides four WIDs and a monitor that binds each enclave to a fixed one; WID virtualization, device admission, the cache fixes, certified sharing, the direct switch, and TDDS are ours. We evaluate \sys's security, scalability, communication, and \ros compatibility. Our contributions are:
\begin{itemize}
    \item \textbf{Admitting a device into a node.} Admission of a device into the node that consumes its data, by the rule that confines the node, with the node driving the device and the checker confining its transfers, validated with DMA engines on the FPGA and in QEMU.
    \item \textbf{What makes the admission sound.} The revocation semantics of a virtualized WID, with a design that manages WIDs and slots as separate resources; three cache conditions on which any WorldGuard platform whose caches hold lines of several WIDs relies, whether its cores are confined by WIDs or by PMP; three defects in an open implementation that broke them, which we found and fixed; and an eviction channel open to the host and to rogue devices, which we measure and close in hardware.
    \item \textbf{Validation on a robotic workload.} Communication that keeps the host off the data path and out of each wake-up, with admission by a deployment-signed participation graph, and an in-enclave DDS under an unmodified client stack that runs a SLAM and planning pipeline fed by a DMA device, with eight edits to cartographer's~\cite{carto} core library, within a single-threaded, latest-sample subset of \ros.
\end{itemize}
\section{Motivation}
\label{s:motivation}

\subsection{\ros Dataflow}
\label{ss:ros2-dataflow}
In \ros~\cite{ros2}, nodes exchange messages over named topics: a publisher reaches every subscriber, and neither knows the other exists. Chained exchanges form a pipeline, from a LiDAR driver through SLAM to a planner, whose accumulated latency draws on its real-time budget~\cite{casini}. Beneath the \ros client library (rcl) and middleware interface (rmw) a node is written against~\cite{ros2}, a DDS implementation such as CycloneDDS~\cite{cyclone} serializes and delivers messages and runs discovery, which establishes who participates in which topic, and quality-of-service (QoS) negotiation; the node links against all of it as one library.

\subsection{Limitations of Existing TEEs}
\label{ss:tee-limitations}

\begin{table}[t]
    \centering
    \resizebox{\columnwidth}{!}{
        \begin{tabular}{lcccc}
            \toprule
            \textbf{TEE} & \textbf{DMA Check} & \textbf{Dev. Admission} & \textbf{Granularity} & \textbf{Unified ID} \\
            \midrule
            SGX~\cite{sgx}             & \ding{51} & \ding{55}  & Enclave   & --        \\
            TDX~\cite{tdx}             & \ding{51} & VM         & VM        & \ding{51} \\
            SEV-SNP~\cite{sev-snp}       & \ding{51} & VM         & VM        & \ding{51} \\
            TrustZone~\cite{trustzone}   & \ding{51} & World      & World (2) & \ding{51} \\
            CCA~\cite{cca}               & \ding{51} & VM         & VM        & \ding{51} \\
            PMP~\cite{pmp}            & \ding{55} & \ding{55}  & Enclave   & --        \\
            sIOPMP$^\dagger$~\cite{siopmp}     & \ding{51} & Enclave   & Enclave   & \ding{55} \\
            \textbf{WorldGuard}$^\ddagger$~\cite{worldguard} & \textbf{\ding{51}} & \textbf{Enclave} & \textbf{Enclave} & \textbf{\ding{51}} \\
            \bottomrule
        \end{tabular}
    }
    \caption{Isolation primitives of representative TEEs. \emph{Dev.\ Admission}: the unit a device can be admitted into. \emph{Unified ID}: a device is admitted under the same identifier namespace and check that confine the CPU side. $^\dagger$Custom hardware. $^\ddagger$Specification v0.4, licensed with SiFive cores~\cite{sifive-p570}; also requires WID-aware caches (\S\ref{ss:cache-conditions}).}
    \label{tab:tee-comparison}
\end{table}

Admitting a sensor or actuator extends no trust to its internals; what must be protected is the data in DRAM between device and node. A TEE's boundary must therefore reach the system bus, admitting a device into an enclave's domain rather than merely keeping it out, and remain light enough to wrap a single node (\autoref{tab:tee-comparison}).

Intel SGX~\cite{sgx} rejects every device transaction to enclave memory, so no device can be admitted. Intel TDX~\cite{tdx}, AMD SEV-SNP~\cite{sev-snp}, and Arm CCA~\cite{cca} admit an authenticated device only into a whole VM; a confidential VM per node would separate nodes, but each would carry a guest kernel, and a device would still join the VM rather than the node. Arm TrustZone~\cite{trustzone} admits devices into one of two fixed worlds. RISC-V PMP~\cite{pmp} is evaluated inside the core, so a device transaction never meets it, a gap Keystone~\cite{keystone} inherits, and an I/O memory management unit (IOMMU)~\cite{riscv-iommu} is programmed by the supervisor-mode (S-mode) software we assume compromised. sIOPMP~\cite{siopmp} closes this gap with an I/O protection unit whose high-priority entries machine-mode (M-mode) firmware holds, but it checks a device against the source identifier (SID) it carries while the CPU side stays under PMP, drawing a node's boundary twice over two namespaces, neither naming the node. \ros needs one check, beyond lower-privileged software's reach, that names a node and its devices together.

\subsection{RISC-V WorldGuard}
\label{ss:worldguard}
RISC-V \wg~\cite{worldguard} provides that check. Proposed by SiFive and donated to RISC-V International~\cite{sifive-worldguard-donation}, where it is being standardized, it is licensed with SiFive's cores~\cite{sifive-p570} and has Linux bindings under review~\cite{lkml-worlds}.

\wg has two parts. A \wgM sits at each initiator, a core or a DMA device, and tags every transaction the initiator issues with a WID. A \wgC sits in front of memory and admits a transaction only if its WID is on the list for the address it targets. Because cores and devices are tagged and checked the same way, one mechanism governs a core's accesses and a device's DMA in one namespace. The lists are held in \wgC slots. Each slot gives an address range, the WIDs permitted there with their read and write permissions, and whether the slot is active. A slot can name several WIDs, and where slots overlap their permissions are OR-combined.

WIDs and slots are distinct resources. \wg supports at most 32 WIDs, while the number of slots is fixed per implementation, and a region shared among several WIDs takes a slot but no WID of its own. Markers and slots are configured from M-mode only, so the host can neither change its own WID nor alter any list.

\subsection{What WorldGuard Leaves to Software}
\label{ss:realization-challenges}
\wg can admit a device into an enclave's domain, but running a \ros pipeline on it leaves three gaps.

\textbf{G1. Scalability.} A deployment runs a few large nodes on its data paths alongside many small ones, and its devices take WIDs as well, against 32 in all. The large nodes need not lose their WIDs, while virtualization lets the many small ones share the rest, so the deployment is not capped when it is designed. Reclaiming a WID, however, revokes a bus-level identity, and the hardware does not say what that requires of the caches or of the others sharing its regions.

\textbf{G2. Efficient Communication.} A slot can admit several WIDs to one region, so the hardware can keep the host off the data path, but it cannot decide who may share a region, nor wake a receiver without the host.

\textbf{G3. In-Boundary Functionality.} Everything a node links against, DDS included, must reside inside its boundary, but DDS's transport and discovery depend on the host. The hardware does not answer how to supply them while running the node unchanged, nor what else its client stack demands.

\textbf{Why cores carry WIDs.} A hybrid that confines cores with PMP and gives WIDs only to devices would need no WID virtualization, but it is sIOPMP's structure (\S\ref{ss:tee-limitations}) with \wg as the I/O unit: the rule admitting a device must admit all cores and so cannot name its node, and the node's boundary is split between PMP and the checker, the divided boundary this paper sets out to remove. Cores carrying WIDs is also the design the specification defines and implementations license and upstream~\cite{worldguard,sifive-p570,lkml-worlds}, so what reclaiming a core's WID requires is a question any deployment with more domains than WIDs will face. Our cache findings apply to a hybrid as well, since its coherent DMA passes the same caches (\S\ref{sec:eviction}); \S\ref{ss:hybrid} compares what the two designs cost and what each trusts.

\section{Threat Model and Assumptions}
\label{s:threat-model}
\sys protects the confidentiality and integrity of \ros node data from sensor to actuator against two adversaries. The first holds root over the host OS~\cite{cve-2017-15102,cve-2017-7184,cve-2019-19626}, including the driver that invokes the security monitor (SM), and may access enclave memory, relaunch a measured binary, and mount Iago attacks~\cite{iago} through every value it passes to the SM or an enclave. The second controls a DMA initiator no node has registered, such as a peripheral whose firmware was compromised remotely~\cite{projectzero-wifi,projectzero-wifi-dma} or a device attached to an exposed port~\cite{cve-2019-18579}. Every initiator sits behind a marker whose WID the SM sets at boot and only M-mode can change, so such an initiator carries a WID that no enclave's rule names. An IOMMU~\cite{riscv-iommu} helps against neither, since the compromised OS writes its tables~\cite{thunderclap}.

\textbf{Trust.} We trust the \wg implementation, its markers, checkers, and caches with the behavior of \S\ref{ss:cache-conditions}, the M-mode firmware, and the deployment authority, which builds the images and signs who may communicate. Structures inside a core carry no WID and remain trusted, and we evaluate no defense against transient execution. Enclave code, client stack included, is measured and assumed free of bugs, including the deserializers that parse a malformed message from a peer; fuzzing them is future work. The host can feed an enclave only the bounded replies of Appendix~\ref{app:syscalls} (\autoref{tab:syscalls}), and a peer, attested but not trusted to behave, is confined to the channels its participation graph names.

\textbf{Devices.} \sys admits a device whose DMA initiator serves one node, such as a sensor with its own engine, a capture DMA, or FPGA fabric. A registered device is trusted with its node's data; its firmware, a spoofed input, or a device attached in its place, which inherits its marker's WID, are out of scope, since only device attestation as in the TEE Device Interface Security Protocol (TDISP)~\cite{tdisp} could distinguish it. A controller is admitted the same way when it is dedicated to one node, as an Ethernet LiDAR's network controller should be: one the host also drives puts the host on the data path and lets its driver point the DMA at a node's memory, which only self-isolating devices prevent~\cite{tdisp}.

\textbf{Out of scope.} Replaying an entire earlier deployment remains possible (\S\ref{sec:replay}), and probing or freezing memory is left to memory encryption, as in other RISC-V TEEs~\cite{keystone,cure,penglai}. Side channels are out of scope, except two that our design creates: the scheduling channel WID virtualization opens (\S\ref{ss:side-channel}) and the eviction channel WID-tagged caches open, which we close in hardware (\S\ref{sec:eviction}). Availability, including the delays notifications impose (\S\ref{ss:transition}), is out of scope as well, since the host schedules.
\section{\sys Design}

\subsection{Overview}
\label{ss:overview}

\begin{figure}[t]
	\centering
    \includegraphics[width=\columnwidth]{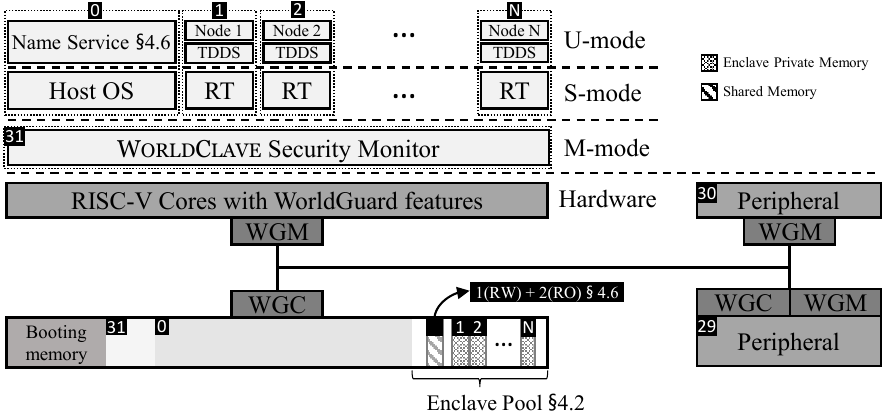}
    \caption{Overview of \sys. Numbered labels are WIDs; WGC and WGM are the \wgC and \wgM.}
	\label{fig:overview}
\end{figure}

\sys isolates each \ros node in its own enclave (\autoref{fig:overview}). A node runs in user mode (U-mode) with its client stack and TDDS, on a runtime (RT) in S-mode that relays its system calls and traps; the host keeps only a name service resolving topic names to channels. The SM in M-mode assigns WIDs, configures the \wgM{}s and \wgC{}s, and mediates every transition. The host holds WID~0, the SM WID~31, enclaves draw WIDs from above 0, and devices hold fixed WIDs from just below the SM's. Each enclave's private memory (EPM) lies in a reserved region, the enclave pool, and admits that enclave's WID alone; a shared region admits several WIDs under different permissions, and a device region admits its device's WID with those of the nodes that exchange data with it, never WID~0 (\S\ref{ss:device}).

\subsection{Memory Layout}
\label{ss:memory-layout}
The host, too, needs a slot: one that admits WID~0 to its own memory. Under PMP this is easy, since a lowest-priority entry can cover all OS memory and enclave entries override it. \wgC slots have no priority. Overlapping slots are OR-combined, so a slot that admits the host must overlap no enclave's private memory, or the host would be admitted there as well. If enclaves could sit anywhere, the host's memory would fragment around them, and the slots the host needs would grow with their number. \sys therefore confines enclaves to one contiguous pool. A single boot-time slot then covers host memory from the SM's region to the pool, however many enclaves come and go. Outside the pool this slot admits the host to the memory it shares with enclaves; inside the pool no slot names WID~0, so the host reaches nothing there.

\subsection{WID Virtualization: Revocation, Not Recycling}
\label{ss:scalability}

The hardware has 32 WIDs, and the host, the SM, and every device each take one. Once the rest are assigned, a new enclave would have no identity of its own and so no isolation. \sys therefore treats a WID as something an enclave holds only while it executes. An enclave that is not running may hold none, and its EPM stays safe in the meantime because no active slot admits any identity to it. Reassigning a WID is not bookkeeping, however. A WID is the access-control identity of every transaction and cache line it marks, so handing it to another enclave revokes one enclave's permission and grants another's. Doing so correctly has three requirements, which the rest of this section takes in turn: the identity's lines must leave the caches before its permission does; every hardware thread (hart) that used it must drop it before running another enclave; and the other participants of its regions must keep their permissions. Beneath the WIDs, slots form a second resource, managed separately; \autoref{tab:wid-vs-slot} contrasts the two.

\begin{figure}
    \centering
    \includegraphics[width=0.98\linewidth]{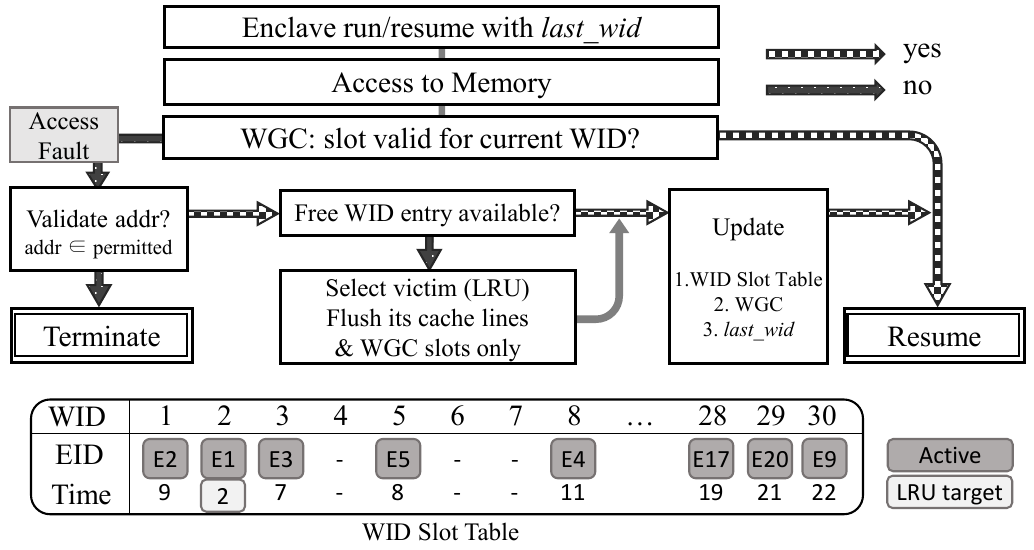}
   \caption{WID virtualization. Every enclave entry secures a WID and confirms the EPM's slot; a shared region without a slot faults through slot~0 and is reinstalled. Time: when the SM last acted on the table row, which orders eviction. EID: enclave ID; WGC/WGM: \wgC/\wgM.}
    \label{fig:slotvirt}
\end{figure}

\textbf{Assigning at entry.} Every path by which an enclave starts or resumes passes one point in the SM (\autoref{fig:slotvirt}). There the SM secures a WID for the enclave: it reuses the WID the enclave last held if that WID is still its own, takes a free one otherwise, and reclaims the least recently used (LRU) one when none is free. It then reinstalls the enclave's permission under that WID on every shared region the enclave has joined that currently holds a slot. A region that holds no slot is covered only by slot~0, which admits no enclave and reports an error, so the enclave's first access there traps to the SM, which installs the slot. A legitimate participant thus never meets a slot that silently denies it.

\textbf{Caches.} The \wgC sits below the caches, so a hit never reaches it. If the SM only cleared a WID's permission, the lines that WID had cached would outlive it, and the WID's next holder could read them. \sys therefore flushes before it revokes. A flush of the inclusive L2 probes each line out of every L1, but empties only lines tagged with the WID the flush is issued under. Reclaiming a WID thus flushes the victim's regions under the victim's WID alone, which leaves the lines of other participants in place; only when a region itself loses its slot or is destroyed does the SM flush it once under each WID it admits. The order matters: a dirty line is written back under its own WID, and if the permission were withdrawn first, that write-back would be refused and the data lost. Between reclamations the cache needs no help from the SM, since a line belongs to one WID at a time and a request under another replaces it (C1, \S\ref{ss:cache-conditions}); that one WID's lines can be flushed on their own is C2.

\textbf{Harts.} The instruction cache receives no coherence probe, so a flush issued on one hart does not empty another hart's instruction lines. The reclaiming hart instead flags every other hart that ran the WID, and each services its flag before it runs any enclave. The SM never chooses a WID that is live on another hart, and enclave WIDs outnumber harts, so a candidate always remains and no quiescence protocol is needed.

\textbf{Other participants.} A shared region admits several identities, and reclaiming one of them must not disturb the rest. Reclamation therefore clears only the victim's permission in each slot and leaves every other permission in place. Another enclave could recover a lost permission by faulting, but the host and a device cannot, so neither is ever made to: the host reaches the memory it shares with enclaves under its boot-time slot, which no reclamation touches, and a device under slots that are never evicted (\S\ref{ss:device}).

\textbf{Slots.} Slots are scarcer than regions, so a region holds one only while it is needed. An enclave's EPM and its host-shared region hold theirs from entry; an enclave-enclave region acquires one lazily, at the first access that traps through slot~0. When no slot is free, the SM evicts the LRU shared region, judging use by the faults and entries it sees, and after those the EPM of the enclave least recently run. An evicted slot returns when its enclave next needs it, at entry or at the access that traps. Evicting a host-shared region's slot removes only the enclave's admission, since the host reaches that region under its boot-time slot. The SM never evicts the running enclave's, boot-time, or device slots (\S\ref{ss:device}).

\begin{table}[t]
\centering
\footnotesize
\renewcommand{\arraystretch}{1.1}
\begin{tabularx}{\columnwidth}{@{} l >{\raggedright\arraybackslash}X >{\raggedright\arraybackslash}X @{}}
\toprule
 & \textbf{WID reclamation} & \textbf{Slot eviction} \\
\midrule
Resource & Enclave WID & \wgC slot \\
Policy   & LRU & Shared first, LRU as the SM observes; then least recently run \\
Trigger  & Evaluated at every entry & Only when no slot is free \\
Flush    & Victim's entire footprint & The evicted region only \\
Teardown & Victim's permission; slot freed when empty & One slot (3 registers) \\
Recovery & Reassigned at next entry & EPM: at entry; shared: on fault \\
Exempt   & Live on other harts; pinned & Running enclave, boot-time slots, device, pinned \\
\bottomrule
\end{tabularx}
\caption{WID reclamation and slot eviction manage different resources under different policies. Reclamation removes only the victim's permission, so other participants keep theirs; a slot eviction leaves the WID valid for the enclave's other regions.}
\label{tab:wid-vs-slot}
\end{table}

\textbf{Pinning.} Virtualization suits small nodes, whose flush is cheap. A node with a deadline and a large EPM cannot afford to lose its WID: its next entry would pay a flush proportional to its EPM (\S\ref{ss:perf-scalability}). A node's manifest, which \S\ref{ss:sharedmem} describes, may therefore declare it pinned. The SM never reclaims a pinned node's WID or evicts its EPM and host-shared slots, and it refuses at creation an enclave whose pinning would leave the unpinned without the WIDs and slots they need. On our board this admits at most twelve pinned nodes, since each holds two of the 29 slots, leaving five for the unpinned.

\subsection{What the Caches Must Guarantee}
\label{ss:cache-conditions}
The \wg specification defines the marker and the checker and leaves the caches between them to the platform. Because a checker below the caches sees no cache hit, conformance to it is not enough for a TEE. \sys requires three cache behaviors: (C1) a line is hit only under the WID that filled it, and a request under another WID evicts it, writing it back under its own WID first if dirty, before refilling it through the checker; (C2) one WID's lines can be removed before its permission is withdrawn; and (C3) a request the checker would deny evicts nothing. We state them for a cache that tags a line with one WID, as the implementation we build on does; a design that cached the checker's verdict per WID would not evict, but owes the same guarantees: hits only for admitted WIDs, nothing cached outliving a revoked permission (\S\ref{ss:scalability}), and no effect of a denied request on another world's lines.

\begin{figure}[t]
\centering
\begin{tikzpicture}[
  font=\scriptsize,
  box/.style={draw, rounded corners=1pt, minimum height=6.4mm, inner sep=1pt},
  kept/.style={draw, fill=gray!25, minimum width=19mm, minimum height=3.6mm, inner sep=1pt, font=\tiny},
  gone/.style={draw, densely dashed, text=gray, minimum width=19mm, minimum height=3.6mm, inner sep=1pt, font=\tiny},
  arr/.style={-{Stealth[length=1.5mm]}, semithick},
  lab/.style={font=\tiny, inner sep=0.8pt},
  x=1mm, y=1mm]
\foreach \p/\y in {a/9.5, b/0} {
  \node[font=\scriptsize\bfseries, anchor=west, inner sep=0pt] at (0,\y) {(\p)};
  \node[box, minimum width=10mm] (h\p) at (11.5,\y) {Host};
  \node[box, minimum width=22mm] (c\p) at (36,\y) {};
  \node[box, minimum width=12mm] (k\p) at (63.5,\y) {Checker};
  \node[box, minimum width=9mm]  (m\p) at (80,\y) {DRAM};
  \draw[arr] (h\p) -- node[lab, above] {load $A$} (c\p);
}
\node[lab, anchor=south] at (36,12.7) {L2 cache};
\node[gone] at (36,9.5) {$A$: WID 1, dirty};
\draw[arr] ([yshift=2mm]ca.east) -- node[lab, above, pos=0.16] {write back} ([yshift=2mm]ma.west);
\draw[arr] ([yshift=-2mm]ca.east) -- node[lab, below] {refill $\boldsymbol{\times}$} ([yshift=-2mm]ka.west);
\node[kept] at (36,0) {$A$: WID 1, dirty};
\draw[arr] ([yshift=2mm]cb.east) -- node[lab, above] {check} ([yshift=2mm]kb.west);
\draw[arr] ([yshift=-2mm]kb.west) -- node[lab, below] {deny} ([yshift=-2mm]cb.east);
\end{tikzpicture}
\caption{The eviction channel and its closure. (a) Without C3, a host load of an enclave's cached line $A$ evicts it, writing it back if dirty, before the checker denies the refill, so the load's time reveals whether $A$ was dirty. (b) With C3, the cache consults the checker first and the line stays.}
\label{fig:eviction}
\end{figure}
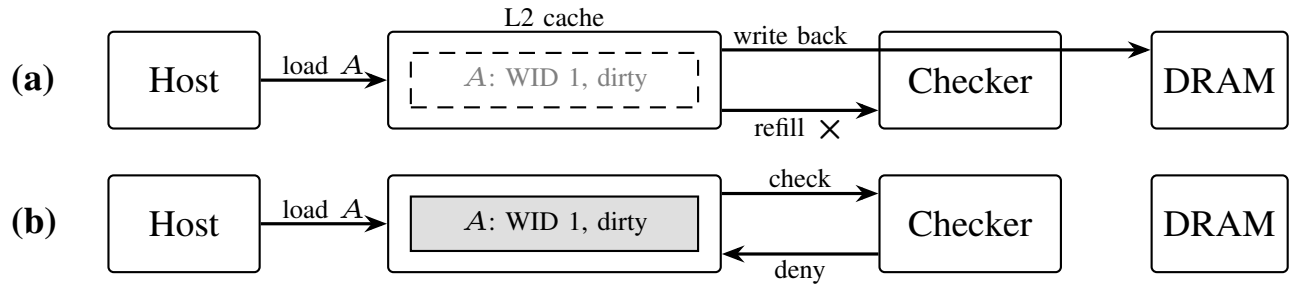

\textbf{Eviction before the check.} C1 says that a request under another WID evicts a line, but not when. A cache that meets C1 and C2 but not C3 evicts first and lets the checker decide afterwards: the line leaves the cache, written back if dirty, before the refill is denied (\autoref{fig:eviction}a). Any WID can then evict another's line simply by requesting its address. The host can evict any line of an enclave, pinned or not, and the time its own denied request takes tells it whether the line was dirty. The channel works at line granularity and needs no priming, which places it closer to a controlled channel~\cite{controlled-channel} than to Prime+Probe~\cite{llc-practical}. A rogue device can evict the same lines by DMA. \sys closes the channel in the cache: a request whose WID differs from a line's consults the checker before evicting and, if denied, leaves the line in place (\autoref{fig:eviction}b), while a legitimate participant's request evicts as before (\S\ref{sec:eviction}).

\textbf{Scope.} These guarantees bind any \wg platform whose caches hold lines of more than one WID, whether or not its cores are confined by WIDs: where DMA is coherent, as on Rocket's front bus, devices' transfers pass the same caches, and where DMA bypasses the caches, a node's dirty lines in a device region must instead be flushed under its WID before the device reads them, which C2 provides. Without C2, a platform could flush its whole cache at a higher cost; without WID-aware caches, it cannot host \sys. The only open register-transfer-level (RTL) implementation of \wg we know of, which we build on, met C1 and C2 only once we fixed three defects in how its caches propagated WIDs (\S\ref{ss:defects}), and lacked C3. SiFive licenses \wg with its cores~\cite{sifive-p570}, and Linux bindings for its checker were proposed in 2026~\cite{lkml-worlds}; whether their caches meet these conditions is not public. The specification should state them (\S\ref{ss:hw-requirements}).

\subsection{Admitting a Device}
\label{ss:device}
Prior TEEs share regions among enclaves, but none admits a device and several enclaves to one region under one rule. In \sys the rule is one slot that names the device's WID and the WIDs of the nodes that exchange data with it. A node recovers from a missing permission by faulting into the SM, which reinstalls it (\S\ref{ss:scalability}); a device cannot fault, so its side of the rule must never be missing. That asks four things of the SM.

\textbf{A permanent identity.} A device's WID and slots are never reclaimed. Were a device's slot evicted, the checker would deny its later DMA, and since a device has no software to take the error and fault, the transfer would simply be lost (\S\ref{sec:sec-host-enclave}). Each device therefore permanently takes one WID, a slot for each region it reaches, and one slot for its registers.

\textbf{The node drives the device.} The register slot names the WID of the node that drives the device, and that node is pinned (\S\ref{ss:scalability}), so the slot never needs rewriting. The node thus programs the device itself, and the host can neither reprogram nor redirect it. The checker in turn confines the device's transfers to the regions its WID is admitted to, whoever programs it.

\textbf{Reclaiming around a device.} Reclaiming a node that joins a device region flushes only that node's lines there. Those of a sensor region are clean and are discarded; those of an actuator region are written back while the rule still admits the node. Neither disturbs the device's own transfers.

\textbf{Creation and joining.} A device-enclave region excludes WID~0. The SM creates it at boot from its own configuration, admitting the device's WID first and then the nodes that join. That configuration also fixes the deployment authority's key, so a node joins a device channel only under a certificate from that key (\S\ref{ss:sharedmem}), which an image the host builds with a key of its own cannot present.

\textbf{Completions.} A device writes by DMA and issues no notification, and its interrupts are not routed to the host, which can neither observe nor consume them. Since our platform does not deliver them to M-mode either, the SM collects completions on its own timer and resumes the waiting node within one 10\,ms period.

\subsection{Carrying a Workload}
\label{ss:sharedmem}
\label{ss:transition}
\label{ss:tdds}
The rest of the design adds no isolation mechanism; it shows that the checker's rule carries a \ros workload, with regions shared among nodes, a receiver woken without the host, and DDS supplied inside the boundary.

\textbf{Sharing a region.} Without shared regions, two enclaves exchange a message by relaying it through the host: the message passes through memory the host can read and is copied twice, with two context switches per hop. \sys instead lets one slot admit several WIDs to one region, the publisher read-write and its subscribers read-only, so a message is written once and read in place. Besides device regions (\S\ref{ss:device}), two kinds of region result. Each enclave's host-shared region, through which it makes outside calls (OCALLs) for host services, lies outside the pool: the host reaches it under its boot-time slot, and a slot of the enclave's own admits the enclave. An enclave-enclave region lies in the pool, under a slot that never names WID~0. The host creates enclave-enclave regions at run time, and the SM checks that each lies within the pool and overlaps no live region. A region lives as long as it has participants, not as long as its creator: when the last participant leaves, the SM zeroes and flushes it, so no message outlives those who exchanged it.

\textbf{Who may join.} A slot admits whichever WIDs the SM writes into it, so the SM must know which enclaves belong on a channel. Naming peers in the image does not work: if each node's image listed the measurements of the peers it accepts, two nodes naming each other could never both be built, and listing only one direction lets a host bind an impostor subscriber first and read every message (\S\ref{sec:sec-host-enclave}). \sys breaks the cycle with a signature. Each image carries a \emph{manifest}, covered by its measurement, that declares the node's channels and roles, the deployment authority's public key, and the generation, a number identifying the deployment's version. After every image is measured, the authority signs, per channel, a participation graph naming the generation, each participant's measurement and role, and how many may join. The host delivers these certificates but cannot forge them.

A node joins in two steps. \emph{Binding} admits the caller only if its certificate, verified against the key in the caller's manifest, names the channel and generation, the caller with its role, and every enclave already bound, and only if that key matches the key of every enclave already bound. \emph{Mapping} then adds the caller's WID to the slot, read-only, or read-write for the one publisher. No certified region admits the host. The graph's participant limit stops a host from running a second copy of a subscriber, while a restarted node rejoins once its predecessor is destroyed; a host that never destroys the predecessor only denies service, as it could by not starting the node.

\textbf{Waking a receiver.} Shared memory removes the host from the data path, but not from waking the receiver: a notification that travels through the host takes six privilege-level transitions. An enclave's trap vector points to the SM even while the enclave waits, so the SM can resolve a notification itself, as any TEE whose monitor owns the trap vector could. A waiting enclave records its hart and the channels it waits on, with an optional timeout as a \ros executor needs. When another enclave notifies a channel, the SM resumes each waiting subscriber without the host, which we call a \emph{direct switch}. A subscriber on another hart is resumed by an inter-processor interrupt (IPI) and runs there while the publisher continues; subscribers on the publisher's hart are resumed in place, one after another. A woken enclave passes the same entry point as any other, so it secures its WID first. Six transitions become two. The SM resumes a subscriber only if it is waiting, and otherwise holds the latest notification.

\textbf{Bounding the switch.} On the publisher's hart, a woken subscriber runs in place for at most an inline budget, which the SM bounds with its own timer; the budget is 1\,ms here and shorter than the host's tick. If the subscriber waits again within the budget, the SM resumes the next subscriber and finally the publisher, so the exchange passes no OS. If not, the SM preempts the subscriber, which completes through its own host process. The direct switch thus removes the host from every wake-up, but from the whole exchange only for callbacks that fit the budget, and the host keeps ultimate control through timer interrupts (\S\ref{ss:hostscheduling}). Inline callbacks run at their publisher's priority, so a node needing independent scheduling belongs on another hart or with direct switching off.

\textbf{DDS inside the boundary.} An unmodified node needs everything its client stack expects of DDS inside the enclave, yet DDS's transport, discovery, and threads depend on the host. TDDS replaces the DDS library rather than intercepting calls to it: linked in place of CycloneDDS beneath the unmodified C++ client library (rclcpp), rcl, and rmw, it implements the CycloneDDS 0.10.5 application binary interface (ABI), so every DDS call resolves to it at static link time (Appendix~\ref{app:gates}). It supplies a subset of DDS, fixed by what the SM can enforce. A channel has one publisher and holds the latest sample, as TRANSIENT\_LOCAL with depth one provides; a slow subscriber's missed samples are reported as lost, and a consumer that needs every sample, as inertial measurement unit (IMU) integration does, learns from a QoS event that it lies outside the subset. There is no discovery: the graph is fixed, a service admits the one client its graph names, and adding or replacing a node takes a new generation the authority signs. Topics carrying the latest reading fit this subset, and so does the dynamic transform topic \texttt{/tf}, which several nodes publish and TDDS merges into one reader at one slot per publisher (\S\ref{ss:perf-comm}). Actions and multi-client services do not, nor do multithreaded executors (\S\ref{ss:multithread}).
\section{Implementation}
\label{sec:implementation}

\subsection{Platforms}
\label{subsec:platform}
We target version 0.4 of the \wg specification. On the FPGA we synthesize the \wg-enabled Rocket SoC of Vyond~\cite{Vyond}, and on QEMU we build on the \wg patch of~\cite{rise-wg-qemu-patch}. Both implement the specification in part, and we changed them as follows; apart from the eviction check in the L2 (\S\ref{sec:eviction}), none of these changes adds a protection mechanism. Vyond supplies a four-WID SoC and a monitor that binds each enclave to a fixed WID; virtualization, device admission, the cache fixes and C3, certified sharing, the direct switch, and TDDS are ours.

\PP{FPGA}
The WorldGuard RTL, including the markers, the checkers, and the WID-aware caches with their WID-selective flush, is Vyond's. We brought the checker in line with the specification, combining the permissions of overlapping slots by logical OR and giving slot~0 the specification's role for transactions that match no other slot. We fixed three defects in how the caches propagate WIDs (\S\ref{ss:defects}), after which the WID-tagged L1 and L2 caches and the WID-selective L2 flush meet C1 and C2 (\S\ref{ss:cache-conditions}), added a router for the checkers' configuration registers, and scaled the SoC from the 4 WIDs of Vyond's main configuration to 32, with the VCU118 integration that requires. Finally, we made the L2 consult the checker before evicting for a request under another WID, so that a request it would deny leaves the line in place, which adds C3 (\S\ref{sec:eviction}). The default bitstream has one core, and a second has four (\S\ref{ss:perf-rq}). A separate bitstream adds two DMA engines, each behind its own \wgM, taking one WID and a slot for each region it reaches and one for its registers.

\PP{QEMU}
QEMU has two harts, a DRAM checker, and two virtual DMA engines we implemented, each under its own WID. The checker model's per-slot matching and permission combination are unchanged. We added the rule by which the trusted world passes regardless of slot matches, as the hardware does; changed when the translation cache is invalidated, which affects only when a check takes effect; and configured the numbers of slots and WIDs.

\PP{Configuration}
Each platform has 32 WIDs and a \wgC of 33 slots, numbered 0 to 32. Enclaves receive 30 WIDs on the FPGA and 28 on QEMU. Four slots are taken at boot (slot~0 and the last slot, whose addresses the specification fixes, and the SM's and host's slots), leaving 29 for enclave regions.

\subsection{Defects in WID Propagation}
\label{ss:defects}
Tracing C1 and C2 through Vyond's RTL, we found three places where its caches carried a WID other than the one the conditions assume. QEMU reveals none of them, since it models no caches.

\textbf{D1. A line written back under the wrong WID.} A lookup reported a WID other than the line's own, so an evicted or missed line went to memory under the requester's WID. We found it when data vanished between nodes: a subscriber read zeros where the publisher had written, at every size, and granting the subscriber write permission made the symptom disappear, since the publisher's dirty lines were being written back under the subscriber's WID and refused. Reversed, it would leak: a node reading a region it shares with a victim would push the victim's dirty lines to memory under its own WID. We made the lookup return the line's own WID and, as its counterpart, record the requester's WID on each newly filled line.

\textbf{D2. A request served under another's WID.} A request queued behind another in the same set inherited that request's world, and in RTL simulation was checked and filled under the earlier requester's permissions; we removed the assignment.

\textbf{D3. Denied data written into the cache.} Data the checker denied was still written into the cache: in RTL simulation it overwrote an unrelated valid line occupying the same cache way, corrupting it without its owner's knowledge; we stopped denied data from being written.

We found D2 and D3 by tracing WID propagation through the RTL and reproduced each in RTL simulation with its fix reverted; neither recurs with the fix. We reported all three defects and the missing check behind the eviction channel (\S\ref{sec:eviction}), with our fixes, to the maintainers by e-mail, and at their request submitted the fixes, with the change that lifts the four-WID limit, as a pull request, which has been merged upstream; this paper describes Vyond as of the snapshot we cite~\cite{Vyond}, which predates the merge. Each is a case the specification leaves open (\S\ref{ss:hw-requirements}).

\subsection{Security Monitor}
\label{ss:sm}
The SM is an M-mode payload on OpenSBI~\cite{opensbi}, built on Vyond's Rust monitor; Appendix~\ref{app:sm-api} (\autoref{tab:sm-api}) lists the functions \sys adds or extends.

\subsubsection{WID Virtualization}
\label{subsubsec:wid-slot-table}
Every entry converges on \texttt{ensure\_world}, which implements \S\ref{ss:scalability}. A flush writes each line address to the L2's flush register and a WID to its FlushWid register, the victim's WID for a reclamation and each admitted WID in turn for a region that loses its slot, and a closing \texttt{fence} orders the writes before the slot writes. A single lock guards the WID and slot tables, but the flush runs outside it: under the lock the SM marks the victim's WID reclaiming, unassignable even to the victim, then flushes unlocked, and retakes the lock only to revoke and reassign. A victim reentering meanwhile receives another WID, and the cache writes back any line still tagged with the old one, which the rule still admits, before refilling it. A reclamation takes 319,081 cycles (3.2\,ms), 76\% of them flushing the 17,408 lines of the benchmark node's 1\,MiB EPM and 64\,KiB host-shared region, and holds the lock for only 2,400 of them. On the four-core bitstream, with two harts reclaiming at once, 4\% of entries waited, 95 cycles at the median and 3,100 at most, against 18\% and 327,000 when the flush held the lock. The flush runs in M-mode and is not preempted: for a 32\,MiB EPM it holds its hart for 74\,ms, during which that hart's host misses timer ticks, and an inline-woken subscriber whose entry reclaims a WID delays its publisher beyond the inline budget. Both arise only for unpinned nodes past the slot or WID budget, which is why data-path nodes are pinned.

\PP{Correctness}
Reclamation preserves four invariants: (I1) a data-cache line tagged with WID $w$ exists only while some slot admits $w$ there; (I2) no transaction carries $w$ between the flush and the revocation; (I3) no hart runs an enclave holding stale instruction lines of $w$; and (I4) other participants keep their permissions. They follow from the flush-before-revoke order, the reclaiming mark, the instruction-cache flags, and clearing only $w$'s bits (\S\ref{ss:scalability}). The TLC model checker explored all 823,849 reachable states of a TLA+~\cite{tlaplus} model with two harts, two WIDs, and three enclaves without a violation, and each of five mutants that drops one of these choices yields a counterexample (Appendix~\ref{app:model}).

\subsubsection{Shared Memory and Participation}
\label{subsubsec:shm}
The SM locates the manifest by scanning the measured range after measurement, and rereads and rehashes the part it uses on every access, so an enclave altering its own image is refused. The call \texttt{bind\_channel} verifies a certificate's Ed25519~\cite{ed25519} signature once per region; \texttt{map\_shm\_region} refuses callers that have not bound and installs the role's permission before the first access, since shared-region rules report no errors. Each engine's control registers take one slot admitting the WID of the node of \S\ref{ss:compat}, and a driver of 90 lines in that node, rather than in the SM, programs and starts transfers. The actuator engine's reads pass through the L2 like the core's, so a line the planner left dirty is evicted under its WID, written back first, before the engine's request refills it (\S\ref{ss:scalability}), and no flush is needed before a transfer.

\subsubsection{Direct Switch}
\label{subsubsec:direct-switch}
The call \texttt{wait\_shm\_set} records a waiter's hart and channels with an optional timeout; \texttt{notify\_shm} resumes a waiter on the same hart in place, arming the SM timer for the inline budget, and one on another hart through that hart's machine software interrupt. A woken enclave that traps for an OCALL or a timer is saved as stopped and continues through its own host process, so the host's scheduler sees an enclave only through that process.

\subsection{TDDS and the Client Stack}
\label{subsec:tdds}
\label{ss:ros-stack}
TDDS reproduces the memory layout of CycloneDDS's serialization types, which the rmw layer inspects directly. Each channel holds the latest sample behind a header whose sequence number doubles as a seqlock, and \texttt{dds\_take} copies a sample into the reader's private memory before deserializing it, so a publisher that alters the region afterwards, even one that bypasses the seqlock, cannot change the bytes the reader parses. A node's readers, guard conditions, and services attach to one waitset, which blocks through \texttt{wait\_shm\_set}, and TDDS's only OCALL resolves a topic's channel at creation. The client stack assumes a Linux process, and each assumption surfaced as an obstacle, a gate, resolved in TDDS, the name service, or the RT (Appendix~\ref{app:gates}); a stub for \texttt{clone} lets a library spawn a thread but not run it, which is why cartographer's thread pool required changes.

\subsection{TCB}
\label{subsec:tcb}
\begin{table}[t]
    \centering
    \footnotesize
    \begin{tabular*}{\columnwidth}{@{\extracolsep{\fill}} l r r @{}}
        \toprule
        \textbf{Component} & \textbf{Keystone} & \textbf{\sys} \\
        \midrule
        SM (C / Rust)                          & 6,994 & 6,436 \\
        \quad \wg isolator integration         & --    & 1,099 \\
        \quad WID virtualization and slots     & --    & 492   \\
        \quad Shared memory and direct switch  & --    & 956   \\
        \quad Other$^\dagger$                  & --    & 3,889 \\
        OpenSBI integration                    & --    & 5,415 \\
        RT                                     & 9,959 & 10,367 \\
        TDDS                                   & --    & 1,294 \\
        \midrule
        \ros client stack (unchanged)          & --    & 31.5\,MiB$^\ddagger$ \\
        \bottomrule
    \end{tabular*}
    \caption{Lines of code, excluding comments and blanks; indented rows break down the SM. $^\dagger$Lifecycle, attestation, crypto, traps, and statistics. $^\ddagger$Static archives, measured into every enclave; a node trusts them on native \ros as well. Keystone's OpenSBI integration is upstream and not counted.}
    \label{tab:loc}
\end{table}
\sys's trusted computing base (TCB) comprises the SM, whose size \autoref{tab:loc} compares with Keystone's, and, in each enclave, TDDS in place of CycloneDDS and 408 lines of RT support; \autoref{tab:loc} lists separately the client stack, measured into every enclave but unchanged. Attestation follows Keystone, and the measurement it signs is the one participation graphs name. The deployment authority, which signs the graphs, is also the remote verifier. \sys provides no sealing: a node that must persist state, such as a map, sends it encrypted to the authority through the host and has it re-provisioned after attestation.
\section{Performance Evaluation}
\label{sec:perf-eval}

\subsection{Research Questions and Setup}
\label{ss:perf-rq}
We ask four research questions (RQs): what isolating a node costs over an existing TEE (RQ1, \S\ref{ss:perf-isolation}); what reclaiming identities costs as enclaves outnumber WIDs and slots (RQ2, \S\ref{ss:perf-scalability}); what admitting a device into a node costs from sensor to actuator (RQ3, \S\ref{ss:compat}); and whether the design carries a \ros workload, in communication and with the client stack unchanged (RQ4, \S\ref{ss:perf-comm}).

Cycle costs, scalability, and latency are measured on the FPGA, whose caches can be observed, with a four-core bitstream for cross-hart costs and a separate one with two DMA engines. The \ros pipeline runs on both platforms: on the FPGA, with one engine as its sensor, we time it from the device to the planner's output, and on QEMU, which is not cycle-accurate, we compare it with native \ros and count instructions. We compare against Keystone, the standard-PMP TEE from which Vyond's monitor, and thus our SM, descends, on a bitstream with the same 100\,MHz Rocket core, 512\,KiB L2, kernel, and runtime; designs that scale past PMP's bound extend the hardware~\cite{penglai,timberv} or, like COFFER~\cite{coffer}, virtualize PMP and admit no device, so their costs would omit the check \sys keeps on every DMA. FPGA results are medians of 1,000 runs unless an experiment states otherwise.

\subsection{Isolation Overhead}
\label{ss:perf-isolation}

\begin{table}[t]
\centering
\renewcommand{\arraystretch}{1.0}
\resizebox{\linewidth}{!}{%
\begin{tabular}{@{}lll >{\centering\arraybackslash}p{1.8cm} >{\centering\arraybackslash}p{2.4cm}@{}}
\specialrule{1.2pt}{0pt}{0pt}
\multicolumn{3}{c}{\textbf{Measurement}} & \textbf{Keystone} & \textbf{\sys} \\
\specialrule{1pt}{0pt}{0pt}
\multicolumn{3}{l}{\textbf{Memory configuration\ }} & 341 & 142 \\
\midrule
\multirow{4}{*}{\textbf{Mem.\ access}} & \multirow{2}{*}{Cache} & ld & 2.04 & 2.05 \\
 & & sd & 1.04 & 1.03 \\
\cline{2-5}
 & \multirow{2}{*}{DRAM} & ld & 64.4 & 68.6 \\
 & & sd & 68.2 & 75.9 \\
\midrule
\multicolumn{2}{l}{\multirow{2}{*}{\textbf{Lifecycle (per page)}}} & Create & 547K & 545K \\
\multicolumn{2}{l}{} & Destroy & 29K & 33K \\
\specialrule{1.2pt}{0pt}{0pt}
\end{tabular}%
}
\caption{Cost of the isolation mechanism in cycles. Memory configuration programs one region (three slot registers; for Keystone, a PMP entry and \texttt{sfence.vma}). ld/sd: 64-bit load/store, mean of 100.}
\label{tab:isolation-overhead}
\end{table}

\PP{Cost of the isolation mechanism}
Cache hits cost the same under both systems (\autoref{tab:isolation-overhead}), since a hit never reaches the \wgC. Every DRAM access passes through it, and a load from DRAM takes 6.5\% longer under \sys and a store 11.3\%, a difference that also includes the rest of the \wg SoC's memory path, since the two systems run on separate bitstreams. Programming a region takes 142 cycles against Keystone's 341; creating an enclave costs about the same per page, and destroying one 33K cycles per page against 29K, including the flush before revocation.

\PP{Application workloads}
On BEEBS~\cite{beebs}, running in an enclave costs 6.7\% under \sys and 6.2\% under Keystone over the same code outside one.

\subsection{Scalability}
\label{ss:perf-scalability}

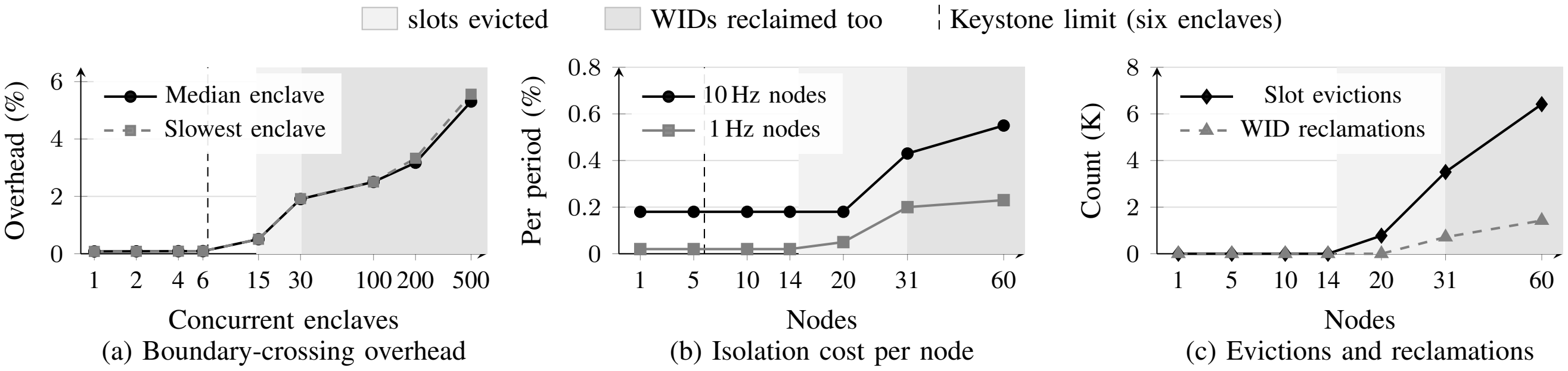
\begin{figure*}[t]
\centering
\resizebox{0.98\textwidth}{!}{%
\begin{tikzpicture}
\begin{groupplot}[
    group style={group size=3 by 1, horizontal sep=1.5cm},
    width=6.2cm, height=3.7cm,
    axis y line=left, axis x line=bottom,
    ymajorgrids=true, grid style={gray!25},
    tick label style={font=\footnotesize},
    label style={font=\small},
    xlabel style={align=center},
    clip=false,
    legend style={at={(0.03,0.97)}, anchor=north west, legend columns=1,
        font=\footnotesize, draw=none, fill=white, fill opacity=0.9, text opacity=1},
]
\nextgroupplot[
    xmode=log, log basis x=10,
    xmin=0.8, xmax=650,
    xtick={1,2,4,6,15,30,100,200,500},
    xticklabels={1,2,4,6,15,30,100,200,500},
    xminorticks=false,
    xlabel={Concurrent enclaves\\(a) Boundary-crossing overhead},
    ylabel={Overhead (\%)},
    ymin=0, ymax=6.5, ytick={0,2,4,6},
]
\fill[gray!10] (axis cs:14.5,0) rectangle (axis cs:30.5,6.5);
\fill[gray!22] (axis cs:30.5,0) rectangle (axis cs:650,6.5);
\draw[black, densely dashed] (axis cs:6.5,0) -- (axis cs:6.5,6.5);
\addplot[black, thick, mark=*, mark size=1.6pt]
    coordinates {(1,0.081) (2,0.085) (4,0.089) (6,0.091) (15,0.507) (30,1.907) (100,2.504) (200,3.173) (500,5.306)};
\addlegendentry{Median enclave}
\addplot[gray, thick, dashed, mark=square*, mark size=1.4pt, mark options={solid}]
    coordinates {(1,0.081) (2,0.085) (4,0.089) (6,0.092) (15,0.506) (30,1.921) (100,2.503) (200,3.329) (500,5.561)};
\addlegendentry{Slowest enclave}

\nextgroupplot[
    xmin=-0.4, xmax=7.2,
    xtick={0,1,2,2.8,3.8,5.0,6.8},
    xticklabels={1,5,10,14,20,31,60},
    xlabel={Nodes\\(b) Isolation cost per node},
    ylabel={Per period (\%)},
    ymin=0, ymax=0.8, ytick={0,0.2,0.4,0.6,0.8},
    yticklabel style={/pgf/number format/fixed, /pgf/number format/precision=1},
]
\fill[gray!10] (axis cs:2.97,0) rectangle (axis cs:5.0,0.8);
\fill[gray!22] (axis cs:5.0,0) rectangle (axis cs:7.2,0.8);
\draw[black, densely dashed] (axis cs:1.2,0) -- (axis cs:1.2,0.8);
\addplot[black, thick, mark=*, mark size=1.6pt]
    coordinates {(0,0.18) (1,0.18) (2,0.18) (2.8,0.18) (3.8,0.18) (5.0,0.43) (6.8,0.55)};
\addlegendentry{10\,Hz nodes}
\addplot[gray, thick, mark=square*, mark size=1.6pt]
    coordinates {(0,0.02) (1,0.02) (2,0.02) (2.8,0.02) (3.8,0.05) (5.0,0.20) (6.8,0.23)};
\addlegendentry{1\,Hz nodes}

\nextgroupplot[
    xmin=-0.4, xmax=7.2,
    xtick={0,1,2,2.8,3.8,5.0,6.8},
    xticklabels={1,5,10,14,20,31,60},
    xlabel={Nodes\\(c) Evictions and reclamations},
    ylabel={Count (K)},
    ymin=0, ymax=8, ytick={0,2,4,6,8},
]
\fill[gray!10] (axis cs:2.97,0) rectangle (axis cs:5.0,8);
\fill[gray!22] (axis cs:5.0,0) rectangle (axis cs:7.2,8);
\addplot[black, thick, mark=diamond*, mark size=2.0pt]
    coordinates {(0,0) (1,0) (2,0) (2.8,0) (3.8,0.776) (5.0,3.507) (6.8,6.416)};
\addlegendentry{Slot evictions}
\addplot[gray, thick, dashed, mark=triangle*, mark size=2.0pt, mark options={solid}]
    coordinates {(0,0) (1,0) (2,0) (2.8,0) (3.8,0) (5.0,0.714) (6.8,1.426)};
\addlegendentry{WID reclamations}
\end{groupplot}
\node[anchor=south, font=\small] at ($(group c2r1.north)+(0,0.25cm)$) {%
    \tikz[baseline=-0.6ex]\fill[gray!10, draw=gray!50] (0,-0.1) rectangle (0.4,0.15);~slots evicted\qquad
    \tikz[baseline=-0.6ex]\fill[gray!22, draw=gray!50] (0,-0.1) rectangle (0.4,0.15);~WIDs reclaimed too\qquad
    \tikz[baseline=-0.6ex]\draw[black, densely dashed] (0,-0.1) -- (0,0.2);~Keystone limit (six enclaves)};
\end{tikzpicture}%
}
\caption{Scalability on the FPGA: (a) boundary-crossing overhead relative to computation, with up to 500 enclaves run round-robin; (b) the share of each node's period spent on isolation under a \ros workload; (c) slot evictions and WID reclamations, which begin at 15 and 31 nodes.}
\label{fig:scale}
\end{figure*}
\PP{How many enclaves}
We created up to 500 enclaves and ran them round-robin, each computing 2,048 SHA-512 digests per slice of about 192\,ms in a 512\,KiB EPM (\autoref{fig:scale}a). Each holds two slots and one WID, so on the FPGA slots run out at 15 enclaves and WIDs at 31. The cycles of a slice spent entering, leaving, and switching, relative to the computation, stay at 0.09\% up to six enclaves and grow to 1.9\% at 30 and 5.3\% at 500, the slowest enclave within 0.3 points of the median; every enclave completed with a correct digest and none starved. Keystone cannot create a seventh: of the core's eight PMP entries, its monitor takes two and each enclave one; more PMP entries would raise the bound but add no device check.

\PP{Under a \ros workload}
In a \ros pipeline every node wakes in its own period, so all compete for WIDs and slots. We increased the number of nodes, each with a 1\,MiB EPM, two at 10\,Hz for every eight at 1\,Hz. A node holds two slots and each channel it touches every period one more, not each it opens, as the next experiment shows, so 29 slots hold 14 nodes that touch no channel, as in this experiment, which isolates the per-node cost, or a chain of ten that touch their channels (\S\ref{ss:perf-comm}). Within the budget, every activation pays 17,600 cycles, 0.18\% of a 10\,Hz node's period, against 15,100 under Keystone within its six enclaves, and isolation takes 1.0\% of the core's cycles in aggregate up to 14 nodes; past it, 3.5\% at 20, 12\% at 31, and 18\% at 60. An activation finding its slots evicted pays 33K cycles for a host-shared region and 284K for an EPM; with LRU eviction, a 10\,Hz node pays 55K per activation even at 60 nodes and a 1\,Hz node 230K, at most 0.55\% of any 1\,MiB node's period (\autoref{fig:scale}b). The binding resource is thus the checker's slot count, an implementation parameter, rather than the 32 WIDs: past it, large nodes, such as a SLAM node whose 32\,MiB EPM takes 74\,ms to flush, must be pinned, up to twelve on our board, while virtualization serves the small ones.

\PP{Real node shapes}
A real node opens dozens of channels, the SLAM and planning nodes of \S\ref{ss:compat} 55 and 19, but touches two or three every period. Of the pipeline's 73 distinct channels, 58 are services the client stack creates regardless, and its working set of about 20 fits the slots, so the SM evicted 51 times while the nodes started and never after. We gave each of $N$ nodes $C$ channels, touched $H$ of them, and ran 1,000 rounds at 10\,Hz. Nodes opening 20 and touching 3 behaved like nodes opening 3: with $N=4$, 17 evictions against none, and 585 cycles per channel access with 20 channels against 808 with three. An idle channel ages out and stays out, so slot pressure is at most $N(2+H)$, set by the channels touched, and less where nodes share a channel, as in a chain's $3k-1$ (\S\ref{ss:perf-comm}); our earlier policy, which took the first registered region, suffered 15,001 evictions and 54,554 cycles per access.

\PP{Reclamation under real nodes}
We ran the SLAM and planning nodes pinned beside 32 unpinned rclcpp nodes on the data path at 1\,Hz, some of which share channels with the pipeline, each in an 8\,MiB EPM, past the 28 WIDs left for enclaves on the DMA bitstream. The SM reclaimed WIDs 5K times, never a pinned node's, and evicted channel slots 10K times; the unpinned nodes met 99.1\% of their periods at 1.9M cycles per activation at the median. The pipeline's latency (\S\ref{ss:compat}) moved from 186 to 195\,ms at the median and from 205 to 231\,ms at the 99th percentile. On the four-core bitstream, 3.6K reclamations flagged another hart's instruction cache, each serviced before that hart's next entry.

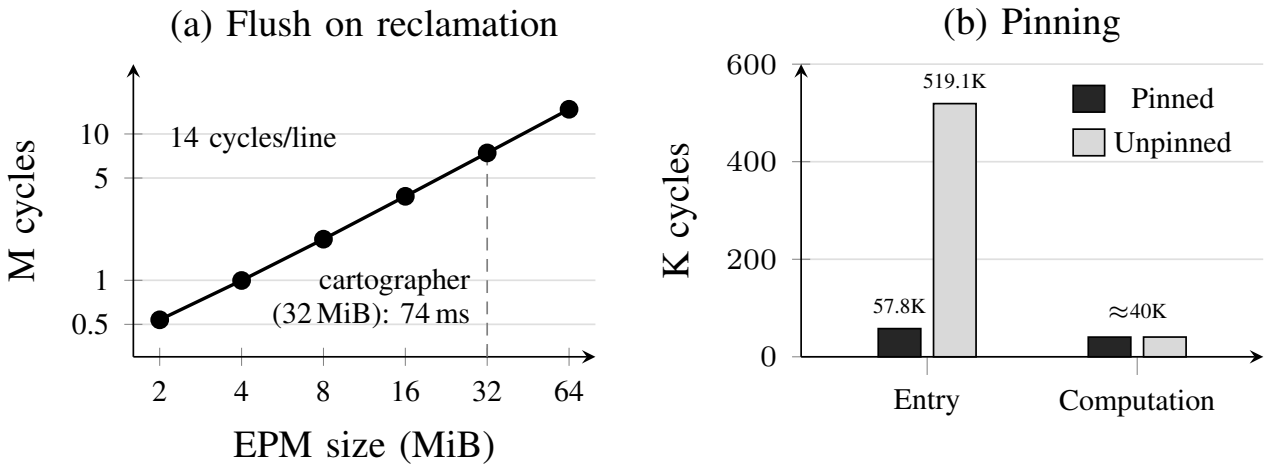
\begin{figure}[t]
\centering
\resizebox{0.98\linewidth}{!}{%
\begin{tikzpicture}
\begin{groupplot}[
    group style={group size=2 by 1, horizontal sep=1.7cm},
    width=5.4cm, height=4cm,
    axis y line=left, axis x line=bottom,
    ymajorgrids=true, grid style={gray!25},
    tick label style={font=\scriptsize},
    label style={font=\small},
    title style={font=\small, yshift=-1ex},
]
\nextgroupplot[
    title={(a) Flush on reclamation},
    xmode=log, log basis x=2,
    xmin=1.6, xmax=80,
    xtick={2,4,8,16,32,64},
    xticklabels={2,4,8,16,32,64},
    xminorticks=false,
    xlabel={EPM size (MiB)},
    ymode=log, log basis y=10,
    ymin=0.3, ymax=30,
    ytick={0.5,1,5,10},
    yticklabels={0.5,1,5,10},
    yminorticks=false,
    ylabel={M cycles},
    clip=false,
]
\addplot[black, thick, mark=*, mark size=1.8pt]
    coordinates {(2,0.537) (4,0.997) (8,1.91) (16,3.75) (32,7.42) (64,14.75)};
\node[font=\scriptsize, anchor=north west, inner sep=2pt] at (axis cs:2,13) {14 cycles/line};
\draw[gray, densely dashed] (axis cs:32,0.3) -- (axis cs:32,7.42);
\node[font=\scriptsize, anchor=east, align=right, inner sep=2pt] at (axis cs:30,0.75) {cartographer\\(32\,MiB): 74\,ms};

\nextgroupplot[
    title={(b) Pinning},
    ybar=3pt, bar width=10pt,
    xmin=0.4, xmax=2.6,
    xtick={1,2},
    xticklabels={Entry, Computation},
    x tick label style={font=\scriptsize},
    ymin=0, ymax=600,
    ylabel={K cycles},
    point meta=explicit symbolic,
    nodes near coords,
    nodes near coords style={font=\tiny, anchor=south},
    legend style={at={(0.98,0.98)}, anchor=north east, font=\scriptsize,
        draw=none, fill=none},
    legend image code/.code={\draw[#1, draw=black] (0cm,-0.09cm) rectangle (0.26cm,0.13cm);},
    clip=false,
]
\addplot[fill=black!85, draw=black] coordinates {(1,57.8) [57.8K] (2,40.4) []};
\addlegendentry{Pinned}
\addplot[fill=gray!30, draw=black] coordinates {(1,519.1) [519.1K] (2,40.5) []};
\addlegendentry{Unpinned}
\node[font=\tiny, anchor=south] at (axis cs:2,48) {$\approx$40K};
\end{groupplot}
\end{tikzpicture}%
}
\caption{(a) Flush cost on reclamation, 14 cycles per line. (b) Entry and computation per activation, with 12 of 32 nodes pinned.}
\label{fig:flush-pin}
\end{figure}

\PP{Flush cost and pinning}
Reclamation flushes the victim's EPM and the shared regions it joins, under the victim's WID, at 14.0 cycles per cache line (\autoref{fig:flush-pin}a); for cartographer's 32\,MiB EPM, that is 74\,ms, most of a 10\,Hz period. This cost reflects our platform: the L2 flushes a WID's lines address by address, walking the whole EPM, whereas a flush of a WID's lines in one operation would be bounded by the L2's 8,192 lines, about 115K cycles at any EPM size, making pinning an option rather than a necessity. With 12 of 32 nodes pinned and the other 20 competing for the rest, none of 382 reclamations hit a pinned node, whose entry took 57,800 cycles at the median against 519,100 unpinned, 9.0$\times$ less, with the computation between entries unchanged (\autoref{fig:flush-pin}b).

\subsection{Admitting a Device}
\label{ss:compat}
A DMA engine, virtual on QEMU and in the fabric on the FPGA, writes scans replayed from recorded frames into a device region admitted to a SLAM enclave, where an unmodified \texttt{cartographer\_ros} node~\cite{carto} builds a map. A planner in a second enclave turns it into a path, which a second engine, under its own WID and driven by the planner, reads from a second device region, as an actuator controller would. Each device thus serves one node, as \S\ref{s:threat-model} assumes, and the host is on no data path from sensor to actuator.

\PP{What a device costs}
Each engine takes one WID, a slot per region, and a slot for its registers, so the two leave 25 slots and 28 WIDs; the pipeline held two of those WIDs and never reclaimed one. A transfer needs no flush before it, since the engine's requests pass the same caches as the core's (\S\ref{subsubsec:shm}). The SM collects completions on its own timer: with a completion delay added to the device model, all of 1,000 transfers were delivered through it, after about 5\,ms at the median and 10\,ms at most. The check that keeps an unregistered device from evicting a node's lines (C3) raises a 4\,KiB hop by 11\% (\S\ref{sec:eviction}).

\PP{From sensor to actuator}
The rate reflects the prototype's core, not the boundary: cartographer alone computes 150\,ms per scan at 100\,MHz, so the engine writes a scan every 1\,s, leaving each scan's latency unchanged. Timed from the engine's write to its reading the path, whose bytes matched every round, on clocks independent of the core's, 1,000 scans took 186\,ms at the median and 205\,ms at the 99th percentile with direct switching on, and 191 and 220\,ms off. Of the median, computation timed inside the enclaves takes 150\,ms in cartographer and 20\,ms in the planner, and collecting the completion 5\,ms; isolation is the remaining 11\,ms with direct switching on and 16\,ms off, measured against the same code's computation rather than a native run; no slot was evicted in steady state.

\subsection{Workload Validation}
\label{ss:perf-comm}
\begin{figure}[t]
\centering
\resizebox{\linewidth}{!}{%
\begin{tikzpicture}
\begin{groupplot}[
    group style={group size=2 by 1, horizontal sep=1.35cm},
    width=5.4cm, height=4cm,
    axis y line=left, axis x line=bottom,
    ymajorgrids=true, grid style={gray!25},
    tick label style={font=\scriptsize},
    label style={font=\small},
    title style={font=\small, yshift=-1ex},
]
\nextgroupplot[
    title={(a) Message size},
    xmode=log, log basis x=2, xmin=180, xmax=80000,
    xtick={256,1024,4096,16384,61440},
    xticklabels={256,1K,4K,16K,60K}, xminorticks=false,
    x tick label style={font=\tiny},
    xlabel={Payload (bytes)},
    ymin=0, ymax=1050,
    ytick={0,250,500,750,1000},
    ylabel={K cycles},
    legend to name=commlegend, legend columns=3,
    legend style={font=\scriptsize, draw=none, /tikz/every even column/.append style={column sep=8pt}},
]
\addplot[gray!60, thick, dashed, mark=triangle*, mark size=2.0pt, mark options={solid}]
    coordinates {(256,46.9) (1024,59.5) (4096,87.7) (16384,259.9) (61440,999.6)};
\addlegendentry{Keystone}
\addplot[gray, thick, mark=square*, mark size=1.6pt]
    coordinates {(256,42.8) (1024,46.4) (4096,58.7) (16384,164.4) (61440,344.7)};
\addlegendentry{\sys, direct off}
\addplot[black, thick, mark=*, mark size=1.6pt]
    coordinates {(256,9.1) (1024,12.2) (4096,24.4) (16384,74.8) (61440,256.8)};
\addlegendentry{\sys, direct on}

\nextgroupplot[
    title={(b) Pipeline length},
    xtick={2,4,6,8,10,12}, xmin=1, xmax=13,
    x tick label style={font=\tiny},
    xlabel={Stages},
    ylabel={p99 latency (ms)},
    ymin=0, ymax=75,
]
\addplot[gray!60, thick, dashed, mark=triangle*, mark size=2.0pt, mark options={solid}]
    coordinates {(2,3.4) (4,12.1) (6,20.3)};
\addplot[gray, thick, mark=square*, mark size=1.6pt]
    coordinates {(2,4.1) (4,13.0) (6,21.0) (8,29.7) (10,36.5) (12,67.3)};
\addplot[black, thick, mark=*, mark size=1.6pt]
    coordinates {(2,2.5) (4,3.8) (6,6.7) (8,9.9) (10,18.9) (12,35.3)};
\addplot[gray!50, densely dashed, forget plot] coordinates {(10,0) (10,75)};
\end{groupplot}
\node[anchor=south] at ($(group c1r1.north east)!0.5!(group c2r1.north west)+(0,0.55cm)$) {\pgfplotslegendfromname{commlegend}};
\end{tikzpicture}%
}
\caption{Communication between enclaves on the FPGA: (a) one hop as the message grows (medians of 90 rounds); (b) 99th-percentile latency as the pipeline lengthens (1,000 rounds). Keystone stops at six stages; past nine, the chain fills every slot (dashed).}
\label{fig:comm}
\end{figure}
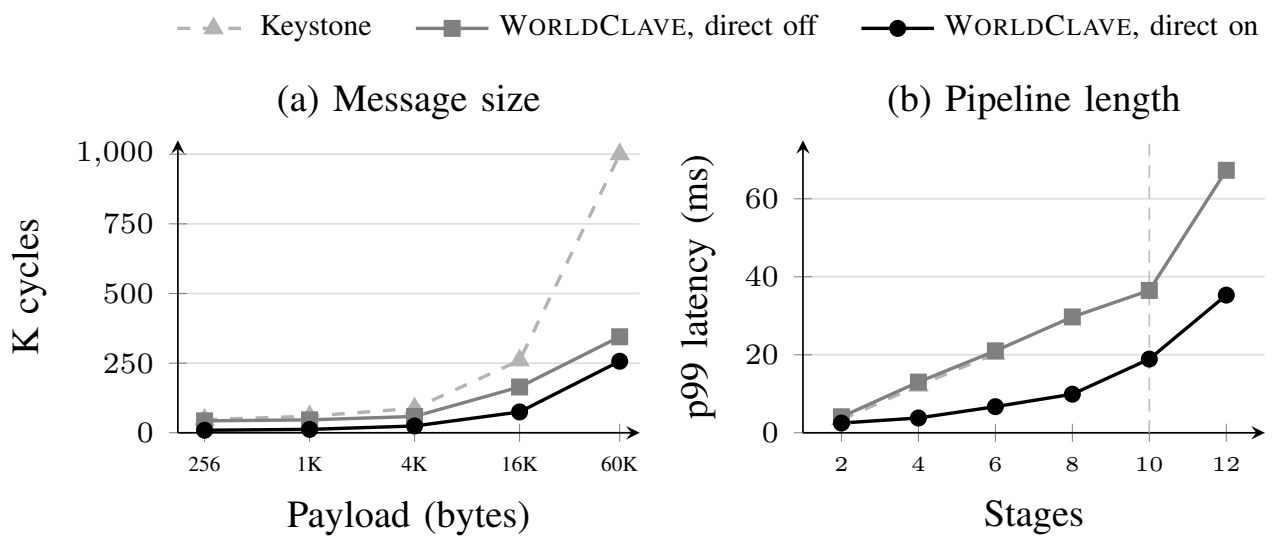

We measure the mechanisms of \S\ref{ss:sharedmem} as validation. We compare Keystone, which wakes the receiver through the host and copies the payload; \sys with direct switching off, which shares the payload in place but still wakes the receiver through the host, as a shared-memory TEE such as Elasticlave~\cite{elasticlave} does; and \sys with direct switching on (\autoref{fig:comm}).

\begin{table}[t]
    \centering
    \footnotesize
    \setlength{\tabcolsep}{3pt}
    \begin{tabular*}{\columnwidth}{@{\extracolsep{\fill}} l r r r r @{}}
        \toprule
         & \multicolumn{2}{c}{\textbf{Same hart}} & \multicolumn{2}{c}{\textbf{Across harts}$^\dagger$} \\
         & Cycles & Speedup & Cycles & Speedup \\
        \midrule
        Keystone         & 33,148 & 1.00$\times$ & 36,923 & 1.00$\times$ \\
        \sys, direct off & 39,742 & 0.83$\times$ & 40,276 & 0.92$\times$ \\
        \sys, direct on  & 6,577  & 5.04$\times$ & 6,654  & 5.55$\times$ \\
        \bottomrule
    \end{tabular*}
    \caption{Wake-up latency in cycles (medians; no data moves), relative to Keystone. The host-woken paths take six transitions, the direct path two. $^\dagger$Four-core bitstream; half a round trip, five runs of 21 round trips each.}
    \label{tab:direct-switch}
\end{table}
\PP{Wake-up and sharing}
With direct switching on, a waiting enclave resumes $5.0\times$ sooner than under Keystone on the same hart and $5.5\times$ across harts (\autoref{tab:direct-switch}); Keystone is faster than direct switching off because its monitor secures no WID and slots at entry. This is the wake-up alone, with no data moved: a callback longer than the inline budget then continues through the host, and through TDDS the wake-up costs 15,600 cycles. Over one hop with a payload (\autoref{fig:comm}a), removing the copy saves in proportion to the bytes, $1.10\times$ at 256\,B to $2.90\times$ at 60\,KiB, and the direct switch a fixed cost, $4.7\times$ at 256\,B but $1.3\times$ at 60\,KiB; combined, \sys is 3.5 to $5.2\times$ faster than Keystone at every size.

\PP{Lines moving between WIDs}
Separated out, a subscriber's first read of each line the publisher wrote cost 100 cycles per line and its later reads none, while the publisher's next write cost 110 per line to take the line back; with two and four subscribers reading in turn, a hop cost 31K and 45K cycles against 24K with one.

\PP{Pipeline latency}
Chaining $k$ enclaves, each computing for 500\,$\mu$s on a 256\,B sample released every 101\,ms, over 1,000 rounds, medians differ by at most $1.8\times$, but from four to twelve stages the 99th percentile differs by 1.9 to $3.4\times$ between direct switching on and the host-woken configurations (\autoref{fig:comm}b), since every host-woken hop waits on the host's scheduler. Keystone stops at six stages; at ten, a chain needs all 29 slots ($3k-1$).

\PP{Where the wake-up matters}
In the pipeline of \S\ref{ss:compat}, every callback outlasts the inline budget, and direct switching moves the median only from 191 to 186\,ms. Where callbacks fit the budget, the whole exchange passes no OS: a chain of three rclcpp nodes, a filter, an estimator, and a controller, each running a callback of about 340\,$\mu$s within a 1\,ms budget, fed by the engine at 30\,Hz, took 7 and 12\,ms at the median and 99th percentile with direct switching on, against 13 and 27\,ms off, over 1,000 rounds; measured from the collection's end rather than the engine's write, the medians were 2 and 7.5\,ms.

\PP{Client stack}
No line of either node, the client stack, or \texttt{cartographer\_ros} changed; the only edits, eight in four files of the cartographer core library, make its thread pool run tasks inline, since an enclave runs one thread, and we wrote the planner, since Nav2~\cite{nav2} would have to be ported to RISC-V with its dependencies. On QEMU, cartographer processed all 60 frames, each with distinct contents and an advancing sequence number. With an odometry node in a third enclave, dynamic \texttt{/tf} flowed from two publishers that TDDS merged into one reader over two channels. Appendix~\ref{app:gates} lists the gates the client stack met inside an enclave and how each was resolved.

\PP{Same behavior as native}
Within this subset, a node behaves as on native middleware. The same node source on native CycloneDDS and on TDDS in an enclave matched message for message under three executor configurations: everything delivered without timers, nothing with six timers under \texttt{spin\_once}, whose executor serves expired timers first and starves the subscription, and everything under \texttt{spin\_some}. Variants of one test node confirm the subset's boundaries: a best-effort subscription of depth five runs unchanged, a reliable one receives a QoS event that its depth was reduced, and one asking to keep all is refused. A node in one enclave also read and set another's parameters through its parameter services, without the host.

\PP{Scale}
Sixteen nodes in eight pairs, opening 288 channels on QEMU's checker, ran to completion with 38 slot evictions and no WID reclaimed, idle channels giving up their slots for later nodes. On the FPGA, a chain of three stages through TDDS with 2\,KiB scans took 1.9 and 2.6\,ms at the median and 99th percentile with direct switching on, against 7.4 and 16.8\,ms off.

\PP{DDS instruction overhead}
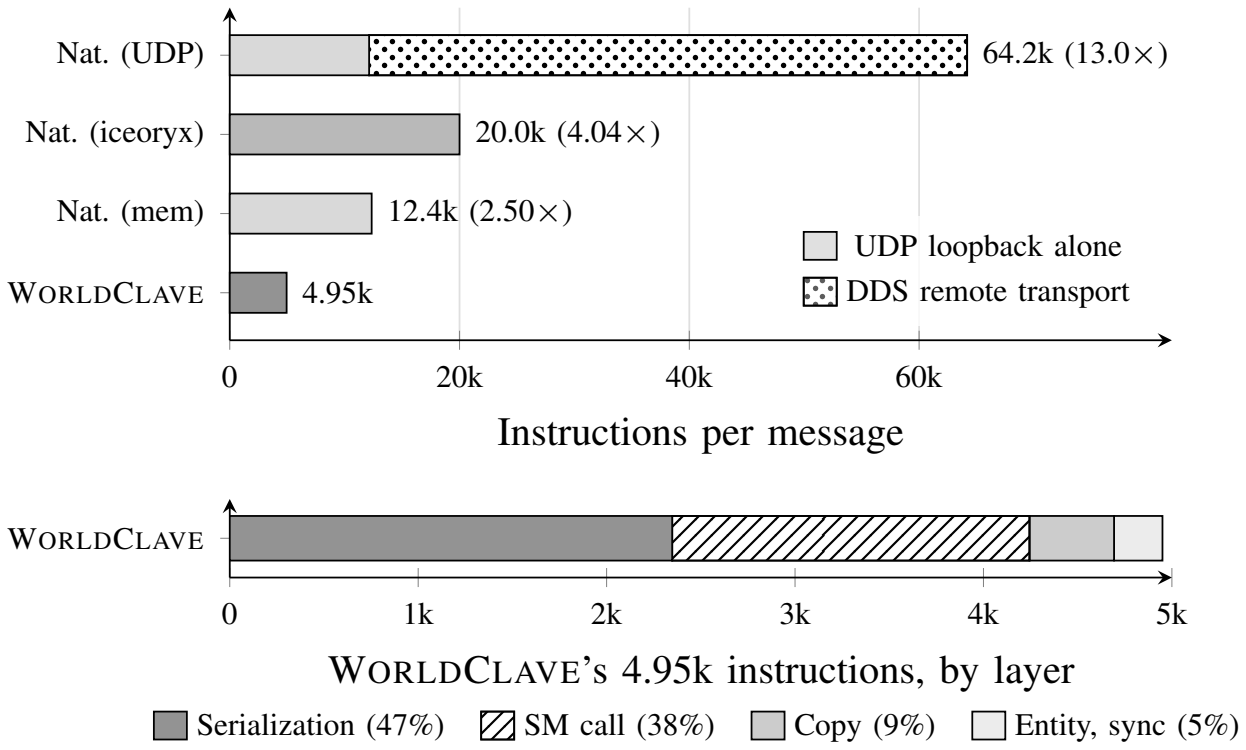
\begin{figure}[t]
\centering
\resizebox{0.98\linewidth}{!}{%
\begin{tikzpicture}
\begin{axis}[
    name=total,
    xbar stacked, bar width=9pt,
    width=9cm, height=4.2cm,
    xlabel={Instructions per message},
    xmin=0, xmax=82000,
    xtick={0,20000,40000,60000},
    xticklabels={0,20k,40k,60k},
    scaled x ticks=false,
    ytick={1,2,3,4},
    yticklabels={\sys, Nat.\ (mem), Nat.\ (iceoryx), Nat.\ (UDP)},
    y tick label style={font=\scriptsize},
    x tick label style={font=\scriptsize},
    ymin=0.4, ymax=4.6,
    axis y line=left, axis x line=bottom,
    xmajorgrids=true, grid style={gray!25},
    label style={font=\small},
    legend style={at={(0.98,0.04)}, anchor=south east, legend columns=1,
        font=\scriptsize, draw=none, fill=white, fill opacity=0.8, text opacity=1},
    legend image code/.code={\draw[#1, draw=black] (0cm,-0.09cm) rectangle (0.26cm,0.13cm);},
    clip=false,
]
\addplot[fill=gray!85, draw=black, forget plot] coordinates {(4950,1) (0,2) (0,3) (0,4)};
\addplot[fill=gray!30, draw=black, forget plot] coordinates {(0,1) (12352,2) (0,3) (0,4)};
\addplot[fill=gray!55, draw=black, forget plot] coordinates {(0,1) (0,2) (20000,3) (0,4)};
\addplot[fill=gray!30, draw=black] coordinates {(0,1) (0,2) (0,3) (12130,4)};
\addlegendentry{UDP loopback alone}
\addplot[fill=white, draw=black, postaction={pattern=crosshatch dots}] coordinates {(0,1) (0,2) (0,3) (52052,4)};
\addlegendentry{DDS remote transport}
\node[font=\scriptsize, anchor=west] at (axis cs:4950,1) {4.95k};
\node[font=\scriptsize, anchor=west] at (axis cs:12352,2) {12.4k (2.50$\times$)};
\node[font=\scriptsize, anchor=west] at (axis cs:20000,3) {20.0k (4.04$\times$)};
\node[font=\scriptsize, anchor=west] at (axis cs:64182,4) {64.2k (13.0$\times$)};
\end{axis}

\begin{axis}[
    at={(total.south west)}, anchor=north west, yshift=-1.25cm,
    xbar stacked, bar width=10pt,
    width=9cm, height=2.2cm,
    xmin=0, xmax=5000,
    xtick={0,1000,2000,3000,4000,5000},
    xticklabels={0,1k,2k,3k,4k,5k},
    scaled x ticks=false,
    ytick={1}, yticklabels={\sys},
    y tick label style={font=\scriptsize},
    x tick label style={font=\scriptsize},
    ymin=0.5, ymax=1.5,
    axis y line=left, axis x line=bottom,
    xlabel={\sys's 4.95k instructions, by layer},
    label style={font=\small},
    legend style={at={(0.5,-1.5)}, anchor=north, legend columns=4,
        font=\scriptsize, draw=none, fill=none,
        /tikz/every even column/.append style={column sep=6pt}},
    legend image code/.code={\draw[#1, draw=black] (0cm,-0.09cm) rectangle (0.26cm,0.13cm);},
]
\addplot[fill=gray!85, draw=black] coordinates {(2348,1)};
\addlegendentry{Serialization (47\%)}
\addplot[fill=white, draw=black, postaction={pattern=north east lines}] coordinates {(1896,1)};
\addlegendentry{SM call (38\%)}
\addplot[fill=gray!40, draw=black] coordinates {(449,1)};
\addlegendentry{Copy (9\%)}
\addplot[fill=gray!15, draw=black] coordinates {(257,1)};
\addlegendentry{Entity, sync (5\%)}
\end{axis}
\end{tikzpicture}%
}
\caption{Instructions per message for a \ros pub/sub exchange under QEMU. Top: \sys against CycloneDDS in one process, over iceoryx shared memory, and over UDP loopback, each multiple relative to \sys. Bottom: \sys's cost by layer.}
\label{fig:tdds}
\end{figure}
We count with QEMU's \texttt{-icount} the instructions from a publisher issuing a 64\,B message to a subscriber receiving it (\autoref{fig:tdds}); these are instruction counts on an emulator, not time. Native \ros needs 64,182 over UDP loopback, most of it DDS's remote transport, 12,352 in one process, and 20,000 over iceoryx shared memory, each running the full DDS stack with QoS, discovery, and a receive thread; \sys needs 4,950, part of the gap being function, since TDDS implements neither discovery nor reliable delivery. Compared at the transport alone, iceoryx's primitive, without isolation, takes 6,190 instructions and TDDS's shim and isolated transport together 4,950, so isolation adds no order of magnitude to the transport, though the two layers do not align exactly. Nearly half of \sys's cost is serialization, and 38\% the SM call that wakes the subscriber without the host.
\section{Security Analysis}
\label{sec:security-eval}

\begin{table}[t]
    \centering
    \footnotesize
    \setlength{\tabcolsep}{3pt}
    \renewcommand{\arraystretch}{1.0}
    \begin{tabular*}{\columnwidth}{@{\extracolsep{\fill}} l l l @{}}
        \toprule
        \textbf{Attack or fault} & \textbf{With \sys} & \textbf{Without} \\
        \midrule
        Host reads EPM (\texttt{/dev/mem})    & \ding{51}\ Faults    & \ding{55}\ \textbf{All read} \\
        Host reprograms device's engine       & \ding{51}\ Dropped   & \ding{55}\ \textbf{Redirected} \\
        Device slot evicted                   & \ding{51}\ 0/60 lost & \ding{55}\ \textbf{53/60 lost} \\
        Impostor subscriber                   & \ding{51}\ Refused   & \ding{55}\ \textbf{All read} \\
        Reclaimed WID's lines                 & \ding{51}\ 0/256     & \ding{55}\ \textbf{256/256} \\
        Revoke before flush                   & \ding{51}\ Data kept & \ding{55}\ \textbf{Data lost} \\
        Host times denied requests$^{\ast}$   & \ding{51}\ 48\%      & \ding{55}\ \textbf{99\%} \\
        Rogue device evicts EPM lines         & \ding{51}\ 0/256     & \ding{55}\ \textbf{256/256} \\
        WID propagation defects (\S\ref{ss:defects}) & \ding{51}\ 0/3 occur & \ding{55}\ \textbf{3/3 occur} \\
        \bottomrule
    \end{tabular*}
    \caption{Security experiments (\ding{51}: stopped; \ding{55}: succeeds). \emph{Without} removes the mechanism that stops the attack or fault. $^{\ast}$Share of the secret's bits recovered; 48\% is chance.}
    \label{tab:security}
\end{table}
We confirm that \sys's mechanisms hold under the threat model (\S\ref{s:threat-model}); \autoref{tab:security} pairs each attack or fault a protection stops with the same case run without it. Every guarantee rests on slot configuration never being delegated below M-mode (\S\ref{ss:worldguard}).

\subsection{Isolation and Admission}
\label{sec:sec-host-enclave}

\PP{Host access}
The SM refuses a host region over a live EPM and an EPM over memory the host had claimed. With \texttt{CONFIG\_STRICT\_DEVMEM} disabled so that the \wgC was the only check, the host read all 1,024 words of its own page through \texttt{/dev/mem}, but on a victim's EPM its first read faulted and its write, posted by the core, was dropped, leaving the victim's pattern intact.

\PP{Where a request is refused}
PMP and \wg both refuse a host load of an enclave's line, but at different points, which we observe in RTL simulation of a single core, with the line cached and dirty in the L1 and the load issued from S-mode. On a stock Rocket with the line under a PMP entry, the L1 reports a tag hit and the line's word reaches the cache's response register in the cycle the access fault is raised, kept from the core only by the pipeline cancelling that response; Rocket cancels it correctly, and with the line absent no request leaves the L1. Under \sys, with PMP open and the line under another WID, the L1 reports no hit although the address matches, its response register stays zero, and the refill it requests under the host's WID is refused below it, by a response that carries zeros rather than the line's data, leaving the line in place; the load takes the same access fault. The refusal thus rests on the cache's tag and the checker rather than on the pipeline (\S\ref{ss:hybrid}).

\PP{Device admission}
On the FPGA, a transfer by the DMA engine under its registered WID to its own region was admitted and the node read exactly the bytes written; transfers to another node's EPM or outside the region were denied with a bus error, and a node that had not joined the device's channel could not start one, since the registers admit a node's WID only once it binds. One permission bit in the slot admits or denies the same transfer, so the checker alone decides. An unregistered WID was denied outright on QEMU and, set from M-mode for the experiment, on the FPGA (\S\ref{sec:eviction}). Writes to the engine's control registers by the host or another node were dropped, and when the SLAM node, which drives the engine, pointed it at another node's EPM, the transfer was denied, since the engine's WID is admitted only to its own regions; with the registers admitted to the host, its write redirected the next transfer into memory it reads. With a second engine driven by the planner, the SLAM node's writes to that engine's registers were dropped, its reads of the path region returned zeros, and the sensor engine it drives, pointed at the path region, had its transfer dropped as well.

\PP{Loud and quiet denials}
EPM slots and slot~0 report errors. Shared-region slots do not, so a requester without permission reads zeros and its write is dropped; this is our checker's choice for slots naming several WIDs, and correctness never depends on it, since a participant's slot is reinstalled before it runs. For a device, quiet loss is a hazard: with device slots evictable, 53 of 60 DMA transfers in the pipeline of \S\ref{ss:compat} were denied and no layer noticed; with device slots exempt from eviction (\S\ref{ss:scalability}), none was, while eviction continued 765 times.

\PP{Participation}
In fourteen cases with measurements taken from the built images, an impostor subscriber bound first read every message without certificates and was refused with them; the SM also refused an impostor publisher, an altered image, and the remaining mismatches of key, channel, role, or binding, while a restarted node rejoined.

\subsection{WID Reclamation and Direct Switch}
\label{ss:sec-newmech}
On the four-core bitstream, the SM's counters show the instruction-cache invalidation for a reclaimed WID issued and serviced before a hart that used it admits its next enclave. Direct switch confers no authority: a waiter wakes only on channels it registered and re-enters through the point that secures its WID, and \texttt{notify\_shm} carries no payload, alters no permission, and may be issued only by the bound publisher.

\PP{Cache invariants on hardware}
With builds that disable each protection, a node left a secret dirty in the cache before its WID was reclaimed, and the WID's next holder read the same addresses: with the flush it read none of 256 lines, without it all 256. Flushed while the rule still admitted the WID, the pattern reached memory; after revocation, the write-back was refused and memory held zeros; flushed under another WID, the victim's lines were untouched and stayed for the next holder.

\subsection{Resilience to Iago Attacks}
\label{sec:iago}
The SM refuses an EPM or an enclave-enclave region that lies outside the pool, and zeroes and flushes freed memory. The host resolves channel names and delivers certificates, but cannot redirect a node, since a region is accepted only if its certificate names the requested channel, nor forge a certificate, nor evict a slot directly, since only an enclave's access installs one; it can induce eviction only by scheduling enclaves, the scheduling channel of \S\ref{ss:side-channel}. A node's parameters are measured: given another frame name and period, the enclave ran with the measured values. The RT checks every offset and length in an OCALL reply against the region the SM supplies before using it, and fuzzing the replies and the SM's interface produced no violation (Appendix~\ref{app:syscalls}).

\subsection{Eviction Channel}
\label{sec:eviction}
We measure the channel a cache without C3 opens (\S\ref{ss:cache-conditions}) and its closure. A test enclave writes line $i$ of a 256-line buffer if and only if bit $i$ of its secret is 1, and the host issues ten denied requests per line. On the unmodified cache, a denied request took 160 cycles when it wrote a dirty line back against 110 otherwise, and the host recovered 99\% of the 256-bit secret from 2,560 requests; flushing an enclave's lines at each exit did not help on several harts, where the host evicts while the enclave runs. A rogue device can evict as well: transfers by the DMA engine under an unregistered WID, each denied by the checker, evicted all 256 of an enclave's dirty EPM lines in each of ten runs. With the cache consulting the checker before it evicts, recovery fell to 48\%, chance, on one hart and on four, the engine's denied transfers evicted 0 of 256 lines, and a 4\,KiB hop rose by 11\%, a cost paid only when a line changes WIDs, never on a hit. This closes eviction by requesting a line's own address, and with it the timing of a line's dirty state; eviction by set conflict, as in Prime+Probe, remains out of scope (\S\ref{s:threat-model}).
\section{Related Work}
\label{s:related-work}
\begin{table*}[t]
    \centering
    \footnotesize
    \renewcommand{\arraystretch}{1.0}
    \begin{tabular*}{\textwidth}{@{\extracolsep{\fill}} l l l l l l @{}}
        \toprule
        \textbf{System} & \textbf{Isolation} & \textbf{Enclaves} & \textbf{Device admission} & \textbf{Sharing} & \textbf{Wake-up} \\
        \midrule
        Keystone~\cite{keystone}            & PMP per enclave    & $\leq N_{PMP}$       & None; DMA unchecked         & Host               & Host \\
        Vyond~\cite{Vyond}                  & WID per enclave    & $\leq 4$             & None                        & Host, enclaves     & Host \\
        Elasticlave~\cite{elasticlave}      & PMP per region     & $\leq (N_{PMP}-2)/2$ & None; DMA unchecked         & Host, enclaves     & Host \\
        COFFER~\cite{coffer}                & Virtualized PMP    & Unbounded            & None; DMA out of scope      & Host               & Host \\
        Sanctum~\cite{sanctum}              & DRAM regions$^*$   & $\leq N_{Reg}$       & None; DMA to OS range only  & Mailboxes (copy)   & Host \\
        TIMBER-V~\cite{timberv}             & Tagged memory$^*$  & Unbounded            & None; DMA out of scope      & Enclaves, m:n      & Host \\
        Penglai~\cite{penglai}              & GPT + MMT$^*$      & Unbounded            & None                        & Relay page         & SM (sync.\ call) \\
        CURE~\cite{cure}                    & ID bus arbiter$^*$ & $\leq 13$            & Enclave's ID, one at a time & Encrypted via host & Host \\
        Composite~\cite{composite}          & PMP (Keystone)$^*$ & $\leq N_{PMP}$       & Bound to an enclave         & Host, devices      & Host \\
        sIOPMP$^\dagger$~\cite{siopmp}      & IOPMP + PMP$^*$    & --                   & Device SID; CPU via PMP     & --                 & -- \\
        \midrule
        \textbf{\sys} & \textbf{Virtualized WIDs}$^\ddagger$ & \textbf{Unbounded}$^\S$ & \textbf{Same rule and namespace as CPU} & \textbf{Host, enc., dev.} & \textbf{SM, direct} \\
        \bottomrule
    \end{tabular*}
    \caption{RISC-V TEE designs. $^*$Requires a new hardware mechanism. $^\dagger$An I/O protection unit, not a complete TEE. $^\ddagger$Requires WID-aware caches the \wg specification does not state (\S\ref{ss:cache-conditions}). $^\S$Past the checker's 29 slots, enclaves run with eviction (\S\ref{ss:perf-scalability}). $N_{PMP}$, $N_{Reg}$: PMP entries, DRAM regions. GPT, MMT: guarded page table, mountable Merkle tree.}
    \label{tab:related-comparison}
\end{table*}
\autoref{tab:related-comparison} shows the tension among prior designs: those that scale give up the device check, and those that admit devices add a mechanism of their own. \sys uses one the RISC-V specification defines, though it relies on caches that meet C1--C3 (\S\ref{ss:cache-conditions}).

\PP{Virtualizing isolation identifiers}
Keystone~\cite{keystone} and Sanctum~\cite{sanctum} cap enclaves at their PMP entries or DRAM regions; TIMBER-V~\cite{timberv} and Penglai~\cite{penglai} lift the cap in modified hardware, COFFER~\cite{coffer} by virtualizing PMP entries, and libmpk~\cite{libmpk} and VDom~\cite{vdom} by virtualizing protection keys and memory domains, each a resource inside the core that no device carries. Vyond~\cite{Vyond}, whose SoC and monitor \sys builds on, binds each enclave to one of its configuration's four WIDs, never reclaims one, and admits no device. Arm ties identity changes to cache maintenance, TrustZone~\cite{trustzone} tagging lines with the non-secure (NS) bit and CCA's monitor cleaning a granule's lines as it moves between physical address spaces~\cite{cca}, but there the identities are fixed and memory moves; \sys keeps memory in place and moves the identity, as often as every entry, while the host and devices sharing a region keep their permissions (\S\ref{ss:scalability}).

\PP{Admitting devices}
TDISP-based device assignment~\cite{tdisp} in TDX Connect and SEV-TIO, CCA's device assignment~\cite{cca}, and CCA extensions for accelerators and integrated devices~\cite{acai,devlore} admit an attested device into a confidential VM, not into one component of a host's software. CURE~\cite{cure} comes closest: its cores tag bus transactions with an enclave ID and each DMA port assigns a device to one enclave at a time, through arbiters of its own and for a fixed 13 enclaves. Composite Enclaves~\cite{composite} add peripheral binding to Keystone, and sIOPMP~\cite{siopmp} draws an enclave's boundary twice, over device SIDs and PMP. \sys admits a device by the same checker rule as the enclave, on a primitive the RISC-V specification defines rather than one built for it.

\PP{Communicating and admitting peers}
Elasticlave~\cite{elasticlave} gives enclaves asymmetric views of shared regions, Penglai shares relay pages with one owner at a time, and TIMBER-V offers many-to-many sharing. These remove the copy; Penglai's monitor also switches directly to a named server enclave in a synchronous call, but none wakes the waiting subscribers of a publication without the host. For admission, TIMBER-V names peers' identities at sharing time and TROS~\cite{tros} attests at run time, either way needing a peer's identity, which is untrustworthy if the host supplies it and circular if an image embeds it. SGX's signer identity~\cite{anati2013sealing}, SCONE's configuration service~\cite{scone}, and MarbleRun~\cite{marblerun} break such circles with a signed manifest; \sys applies the idea to the hardware's admission rule, enforced in each slot.

\PP{Securing ROS}
DDS Security~\cite{dds-security}, SROS2~\cite{sros2}, and namespace or container isolation~\cite{xia2025} rest on a trusted OS whose root can steal keys or bypass policy~\cite{deng2022}, and none protects data in use. TROS, the only prior TEE for ROS we know of, places ROS~1 nodes in SGX enclaves, routes messages through the host, and admits no device; ROS~1 keeps its transport in the node, so TROS never faces \textbf{G3}.
\section{Discussion}
\label{s:discussion}

\PP{Interrupting the host}
\label{ss:hostscheduling}
Waking a subscriber on another hart interrupts the host running there from M-mode, unmaskably, for at most the inline budget, as a system management interrupt would. A misbehaving publisher--subscriber pair can occupy that hart up to the subscriber's duty cycle, which a per-channel rate limit would bound; a deployment that cannot afford this dedicates harts or turns direct switching off. The host's timer still preempts every enclave.

\PP{Lessons for WorldGuard implementations}
\label{ss:hw-requirements}
The three cache conditions of \S\ref{ss:cache-conditions} belong in the specification: the three defects we found (\S\ref{ss:defects}) all propagated WIDs incorrectly inside the cache, one surfacing only as data that vanished on the FPGA, and without C3 the eviction channel of \S\ref{sec:eviction} stays open. We tested these conditions on Vyond's RTL and did not prove them; checking them as properties of a cache's RTL is the next step. The slot budget, not the WID count, sets how many nodes \sys isolates cheaply, yet the specification requires as few as one slot~\cite{worldguard}, and more slots would postpone eviction but not reclamation, since WIDs are capped at 32.

\PP{Cost of a hybrid}
\label{ss:hybrid}
A hybrid that confines cores with PMP and gives WIDs only to devices (\S\ref{ss:realization-challenges}) is the cheaper design past the slot budget, and \autoref{tab:hybrid} sets the two designs side by side for $N$ nodes, each touching $H$ channels, and $D$ devices. We model its activation from costs measured on the same bitstream: the boundary's 15,478 cycles with the WID and slot steps skipped, plus 375 to rewrite two PMP entries, 15,853 in all, omitting TLB refills after \texttt{sfence.vma} and IPIs to other harts. Within the slot budget the two cost about the same, 17,600 cycles against 15,853; past it the hybrid is cheaper, since it reclaims by rewriting PMP entries where \sys flushes, 284K cycles for a 1\,MiB EPM, though a node touching more than four channels exceeds the six PMP entries its hart leaves of eight and needs PMP virtualized as in COFFER~\cite{coffer}. Beyond cost, the designs differ in what the device rule can name and in where the trust sits: a hybrid's isolation rests on each core's pipeline, \sys's on the caches and the checker. TEESec~\cite{teesec} shows what the former can cost: on out-of-order RISC-V cores running Keystone, a faulting load of a cached enclave line transiently forwards its data to dependent instructions. Under \wg such a load finds no hit in the cache (\S\ref{sec:sec-host-enclave}), though we evaluate no out-of-order core.

\begin{table}[t]
\centering
\footnotesize
\renewcommand{\arraystretch}{1.05}
\begin{tabularx}{\columnwidth}{@{} l >{\raggedright\arraybackslash}X >{\raggedright\arraybackslash}X @{}}
\toprule
 & \textbf{WorldGuard-only} & \textbf{Hybrid (PMP + device WIDs)} \\
\midrule
Isolation rests on & Marker, caches (C1--C3), checker & Each core's PMP and pipeline \\
Device rule      & Names the node and its devices & Admits all cores; the node is held in PMP \\
Resources        & $N{+}D$ WIDs; at most $N(2{+}H)$ slots & $2{+}H$ PMP entries per hart; slots for device regions \\
Activation       & 17,600 cycles in budget & 15,853 cycles at any count \\
Reclaim          & Flush, 14 cycles per line & Rewrite PMP entries, no flush \\
Cache conditions & All three & C1 and C3, for lines devices touch \\
Eviction channel & Open to host and devices; closed by C3 & Open to devices; closed by C3 \\
\bottomrule
\end{tabularx}
\caption{WorldGuard-only isolation against a hybrid. Costs are measured on the same bitstream; the hybrid's activation is modeled.}
\label{tab:hybrid}
\end{table}

\PP{Devices}
\label{ss:full-pipeline}
Our engines are real DMA initiators at the bus, and nothing in their admission is specific to them: the checker treats every initiator alike, and only the sensor behind them is replayed. Any device with an initiator of its own is admitted by the same slot, with its driver in its node, as an Ethernet LiDAR is through a network controller dedicated to that node; we attached none, and our platform does not yet deliver device interrupts to a node. Only a controller the host also drives is excluded, as it puts the host on the data path under any TEE, unless an IOMMU tags each function with its node's WID.

\PP{Limits and side channels}
\label{ss:multithread}
\label{ss:side-channel}
\label{sec:replay}
An enclave runs one thread, as in released Keystone, whose monitor and runtime support no multithreaded enclave. WID virtualization opens a scheduling channel: timing its entries, an enclave learns only whether its resources were taken, and only past the slot budget. A host can replay an earlier deployment, including a node later found vulnerable; preventing it needs a monotonic counter our platforms lack.
\section{Conclusion}
\sys draws a TEE boundary around each \ros node on RISC-V WorldGuard, admitting its devices by the rule that confines its code. Reclaiming a bus-level WID is a revocation, and a WorldGuard platform must specify how its caches carry identities: the one we build on propagated them incorrectly in three places and evicted before the checker denied, letting a host recover 99\% of an enclave's secret and a rogue device evict every line it probed, which our change brings to chance and to none. These requirements bind a platform that confines its cores with PMP as well, wherever its DMA is coherent. A SLAM and planning pipeline fed by a DMA device validates the design with the \ros client stack unchanged.

\IEEEpeerreviewmaketitle

\ifCLASSOPTIONcompsoc
\else
\fi

\section*{Acknowledgments}
This research was supported in part by the Institute of Information \& communications Technology Planning \& Evaluation (IITP) grant funded by the Korea government (MSIT) (No.~RS-2024-00459774, RISC-V based system software development for open ecosystem of SDR).

\bibliographystyle{IEEEtran}
\bibliography{ref}

\clearpage
\appendices
\section{Security Monitor Functions}
\label{app:sm-api}
\autoref{tab:sm-api} lists the functions \sys adds to or extends in the SM (\S\ref{ss:sm}).

\begin{table*}[t]
\centering
\footnotesize
\renewcommand{\arraystretch}{1.05}
\begin{tabularx}{\textwidth}{@{} l l X @{}}
\toprule
\textbf{Caller} & \textbf{Function} & \textbf{Role} \\
\midrule
\multirow{4}{*}{Host}
 & \texttt{create\_shared\_mem}     & Host-shared region outside the pool, with a slot admitting the enclave \\
 & \texttt{create\_enclave\_shm}$^*$ & Enclave-enclave region at a pool-checked address \\
 & \texttt{enter\_enclave}          & Initial enclave execution \\
 & \texttt{resume\_enclave}         & Enclave resumption \\
\midrule
\multirow{7}{*}{Enclave}
 & \texttt{bind\_channel}$^*$       & Bind to a declared channel: verify the certificate, check role and participants \\
 & \texttt{map\_shm\_region}$^*$    & Map a bound region, adding the caller's WID with its role's permission \\
 & \texttt{find\_dev\_shm}$^*$      & Obtain a device-enclave region's identifier from the SM \\
 & \texttt{wait\_shm}$^*$ / \texttt{wait\_shm\_set}$^*$ & Wait on one or several channels for the direct switch \\
 & \texttt{notify\_shm}$^*$         & Notify a channel, resuming its waiters directly \\
 & \texttt{attest\_enclave}         & Produce a signed attestation report \\
\midrule
\multirow{4}{*}{Internal}
 & \texttt{ensure\_world}$^*$ & Common entry point: secure a WID and the EPM's slot \\
 & \texttt{assign\_wid}$^*$ & WID from current holding, a free entry, or LRU reclamation \\
 & \texttt{flush\_world\_footprint}$^*$ & Flush a reclaimed WID's regions and remove its permission \\
 & \texttt{acquire\_slot}$^*$ / \texttt{load\_enclave\_slot}$^*$ & Obtain or reinstall a slot, evicting shared regions first \\
\bottomrule
\end{tabularx}
\caption{SM functions \sys adds or extends. \emph{Caller}: the host, an enclave via an ecall, or the SM itself. $^*$No counterpart in upstream Keystone. Internal functions are abridged.}
\label{tab:sm-api}
\end{table*}

\section{Gates in the \ros Client Stack}
\label{app:gates}
\autoref{tab:gates} lists, in the order encountered, the gates a \ros node met inside an enclave (\S\ref{ss:ros-stack}). rcl's \texttt{dlopen} of type support and its rmw implementation resolves statically through two switches the upstream build provides; the rest were resolved in TDDS, the name service, or the RT, which gained stubs for \texttt{futex}, \texttt{clone}, and four other calls, \texttt{MAP\_STACK} and \texttt{PROT\_NONE} mappings, floating-point state across traps, and \texttt{.eh\_frame} loading.

\PP{TDDS implementation}
Twenty-two compile-time assertions check that TDDS's serialization types match CycloneDDS's layouts. A channel's header is 8 bytes; a reader that finds a write in progress retries a bounded number of times and gives up, so a fast publisher stalls no reader, and the skipped sample appears at the next read as a gap in sequence numbers, reported as lost. The rclcpp executor often attaches more than 20 entities to a node's waitset, on which \texttt{dds\_waitset\_wait} blocks under \texttt{rclcpp::spin()} and polls under \texttt{rclcpp::spin\_some()}.

\PP{TDDS symbols}
Of the 98 symbols the rmw layer requires, 10 connect a node to its channels, 35 keep enclave-local state such as entities and QoS, and 53 either have no meaning here, such as iceoryx~\cite{iceoryx} allocators, or could be answered only by discovery, such as matched-endpoint counts, reported as zero. A service decomposes into a request and a reply channel, and TDDS answers whether it is ready by asking the SM whether both ends have joined. A node that waits for a matched subscriber before publishing would therefore wait forever; none of ours does.

\begin{table}[t]
    \centering
    \resizebox{\columnwidth}{!}{
        \begin{tabular}{lll}
            \toprule
            \textbf{Layer} & \textbf{Gate} & \textbf{Resolved by} \\
            \midrule
            rcl     & Type-support \texttt{dlopen}            & Build switch (ament index overlay) \\
            rcl     & rmw implementation \texttt{dlopen}      & Build switch (\texttt{DISABLE\_RUNTIME\_SELECTION}) \\
            rcl     & Readers on built-in discovery topics    & TDDS (placeholder handles) \\
            rcl     & \texttt{ros\_discovery\_info} channel   & Deployment declaration \\
            rcl     & Unconditional discovery thread          & RT (\texttt{clone} stub) \\
            rcl     & \texttt{rt/} topic-name prefix          & Host name service \\
            rcl     & QoS read-back requires history          & TDDS (QoS store) \\
            rcl     & \texttt{rcl\_take} fails                & TDDS (\texttt{dds\_take}) \\
            rclcpp  & On-demand \texttt{/rosout}, parameters  & TDDS (channel allocation) \\
            rclcpp  & Entity count                            & TDDS (table size) \\
            rclcpp  & Executor waits on many entities         & TDDS (waitset, guard conditions) \\
            App     & Lua configuration                       & Serialized config; link-time stubs \\
            App     & Message larger than 4\,KiB              & TDDS (capacity from region size) \\
            App     & cartographer thread pool                & Inline execution (4 files, 8 edits) \\
            \bottomrule
        \end{tabular}
    }
    \caption{Gates a \ros node met inside an enclave, in the order encountered, and how each was resolved. No line of rcl, rmw, rclcpp, or cartographer\_ros was changed; only the cartographer core library beneath cartographer\_ros was edited.}
    \label{tab:gates}
\end{table}

\section{System Calls Forwarded to the Host}
\label{app:syscalls}
\autoref{tab:syscalls} classifies every system call an enclave can make (\S\ref{sec:iago}).

The RT converts an offset in an OCALL reply to a pointer only after checking it against the region's base and size, which the SM supplies on every entry, and every forwarded call copies the smaller of what the host returned and what was asked, a size the node fixes, or a scalar (\autoref{tab:syscalls}); channel contents, device frames, and manifest parameters never travel this path. We disabled four defective forwarders inherited from the base runtime, one a genuine leak, since none lies on \sys's paths. Under a fixed seed, 4,000 manipulated replies of 13 kinds produced no violation, and 11,600 randomized calls to the SM's 29 functions were refused where invalid, never faulted or hung it, and left other enclaves and the slot configuration unchanged.

\begin{table}[t]
    \centering
    \footnotesize
    \begin{tabularx}{\columnwidth}{@{} l >{\raggedright\arraybackslash}X @{}}
        \toprule
        \textbf{Served by} & \textbf{Calls and check on the reply} \\
        \midrule
        \multicolumn{2}{@{}>{\raggedright\arraybackslash}p{\columnwidth}@{}}{\emph{Forwarded to the host}: success status, pointer inside the host-shared region, and at least the minimum length are checked for all; then:} \\
        \quad Data in    & Read family: copies $\min(\text{returned}, \text{requested})$, never past the caller's buffer \\
        \quad Fixed-size & Status queries, pipe creation: copied at a size the node fixes, only on success \\
        \quad Scalar     & 13 calls: return value passed through; arguments confined to the host-shared region \\
        \midrule
        SM               & Randomness, exit \\
        RT               & \texttt{brk}, \texttt{mmap}; stubs for \texttt{clone}, \texttt{clone3}, \texttt{futex}, \texttt{set\_robust\_list}, \texttt{prlimit64}, \texttt{readlinkat} \\
        Hart             & Time, from the hart's own counter \\
        \midrule
        Disabled         & Rename: copies a fixed size per pointer, leaking enclave memory past the string \\
                         & Get working directory: ignores the host's return value and its terminator \\
                         & Event wait: copies one event regardless of the count reported \\
                         & Change directory: ignores its argument and reports success \\
        \midrule
        Refused          & All other calls, including the 13 networking calls compiled into no runtime \\
        \bottomrule
    \end{tabularx}
    \caption{How an enclave's system calls are served. Of the 41 Linux calls the deployed runtime handles, forwarded calls fall into three kinds of check, and in the current deployment a host reply is copied into enclave memory at only four points. Four defective forwarders inherited from the base runtime are disabled.}
    \label{tab:syscalls}
\end{table}

\section{Model of WID Reclamation}
\label{app:model}
The TLA+ model has harts enter through the SM's entry point, which reuses, takes, or reclaims a WID; reclamation marks the victim reclaiming under the lock, flushes it region by region without the lock, and retakes the lock to revoke, reassign, and flag the other harts. It abstracts each region to one cache line in a shared, inclusive cache, treats an eviction and its refill as one step, as the cache's set lock makes them, and includes a shared region with two participants and the host's accesses under WID~0; it omits devices, whose WIDs are never reclaimed and whose regions a reclaimed node's flush touches only for that node's lines (\S\ref{ss:scalability}), and timing. With two harts, two WIDs, and three enclaves, TLC explored all 823,849 reachable states to depth 34 without a violation. \autoref{tab:mutants} lists the mutants, each of which yields a counterexample. With three harts, three WIDs, and four enclaves, TLC explored 26.9 million states to depth 12 without a violation before we stopped it.

\begin{table}[h]
\centering
\footnotesize
\renewcommand{\arraystretch}{1.05}
\begin{tabularx}{\columnwidth}{@{} >{\raggedright\arraybackslash}X >{\raggedright\arraybackslash}X @{}}
\toprule
\textbf{Mutant} & \textbf{Violated} \\
\midrule
Victim WID not marked reclaiming & Two harts share a WID; leak and lost write-back \\
Revoke before flushing           & I1; lost write-back \\
No instruction-cache flags       & Stale code run under a reassigned WID \\
Tear a shared rule down whole    & I4: a participant loses its permission \\
Reclaim a WID live on another hart & Two harts share a WID; leak and lost write-back \\
\bottomrule
\end{tabularx}
\caption{Mutants of the reclamation protocol and the property each violates.}
\label{tab:mutants}
\end{table}

\end{document}